\documentclass[10pt,reqno,a4paper]{amsart}
\usepackage[british]{babel}
\usepackage{amssymb,amstext,amsthm,eucal,bbm,mathrsfs,amscd}
\usepackage{bbold}
\usepackage{stmaryrd}
\usepackage[hmargin=1in]{geometry}
\usepackage{array,slashed}
\usepackage[svgnames,table]{xcolor}
\usepackage[utf8]{inputenc}
\usepackage[small]{eulervm}
\usepackage{enumitem,multicol,cite}
\usepackage[unicode]{hyperref}
\hypersetup{%
  pdftitle   = {Extended Killing superalgebras for lorentzian three-manifolds},
  pdfkeywords = {Spencer cohomology, Lie superalgebras, three dimensions},
  pdfauthor  = {Paul de Medeiros, Jos\'{e} Figueroa-O'Farrill},
  pdfcreator = {\LaTeX\ with package \flqq hyperref\frqq},
  linkcolor=NavyBlue,
  citecolor=ForestGreen,
  urlcolor=OrangeRed,
  anchorcolor=OrangeRed,
  colorlinks=true
}
\newcommand{\half}{\tfrac12}

\newcommand{\fK}{\mathfrak{K}}

\newcommand{\fR}{\mathfrak{R}}
\newcommand{\fS}{\mathfrak{S}}

\newcommand{\fX}{\mathfrak{X}}

\newcommand{\fk}{\mathfrak{k}}

\newcommand{\fp}{\mathfrak{p}}
\newcommand{\fr}{\mathfrak{r}}

\newcommand{\fso}{\mathfrak{so}}

\newcommand{\fsu}{\mathfrak{su}}

\newcommand{\Cl}{\mathrm{C}\ell}

\newcommand{\rd}{\mathrm{d}}
\newcommand{\SO}{\mathrm{SO}}

\newcommand{\RR}{\mathbb{R}}
\newcommand{\CC}{\mathbb{C}}

\newcommand{\ZZ}{\mathbb{Z}}

\newcommand{\eD}{\mathscr{D}}

\newcommand{\eL}{\mathscr{L}}

\newcommand{\eN}{\mathscr{N}}

\renewcommand{\dim}{\mathrm{dim}}

\newcommand{\AdS}{\mathrm{AdS}}

\DeclareMathOperator{\Aff}{Aff}

\DeclareMathOperator{\Hom}{Hom}
\DeclareMathOperator{\End}{End}

\DeclareMathOperator{\Mat}{Mat}

\DeclareMathOperator{\tr}{tr}

\allowdisplaybreaks[1]
\numberwithin{equation}{section}
\newtheorem{thm}{Theorem}[section]
\newtheorem{prop}[thm]{Proposition}
\newtheorem{lem}[thm]{Lemma}

\theoremstyle{definition}

\theoremstyle{remark}

\begin{document}

\title{$\eN$-extended Killing superalgebras for lorentzian three-manifolds}
\author[de Medeiros]{Paul de Medeiros${}^\dagger$}
\author[Figueroa-O'Farrill]{José Figueroa-O'Farrill}
\address[PdM]{Department of Mathematics and Physics, University of
  Stavanger, 4036 Stavanger, Norway}

\address[JMF]{Maxwell Institute and School of Mathematics, The
  University of Edinburgh, James Clerk Maxwell Building, Peter Guthrie
  Tait Road, Edinburgh EH9 3FD, Scotland, UK}

\email[PdM]{\href{mailto:paul.demedeiros@uis.no}{paul.demedeiros[at]uis.no}, ORCID: \href{https://orcid.org/0000-0002-2730-7251}{0000-0002-2730-7251}}
\email[JMF]{\href{mailto:j.m.figueroa@ed.ac.uk}{j.m.figueroa[at]ed.ac.uk}, ORCID: \href{https://orcid.org/0000-0002-9308-9360}{0000-0002-9308-9360}}

\date{\today}
\begin{abstract}
  We compute the Spencer cohomology of the $\eN$-extended Poincaré
  superalgebra in three dimensions. This prescribes a Killing spinor
  equation for a class of three-dimensional lorentzian spin
  manifolds. We investigate which of these geometries admit the
  maximal number of Killing spinors. For $\eN=1$ and $\eN=2$, we
  classify all such maximally supersymmetric backgrounds, up to local
  isometry. In addition, we prove that the $\eN=2$ Killing spinors
  generate a Killing superalgebra: without R-symmetry in general, and
  with R-symmetry provided the background one-form is divergence-free,
  which is automatic for maximal supersymmetry. In both cases,
  we recover precisely the Killing spinor equations characterising
  rigid supersymmetric backgrounds of the known $(2,0)$ and $(1,1)$
  off-shell cosmological Poincaré supergravity theories in three
  dimensions.
\end{abstract}

\maketitle
\tableofcontents
\thanks{${}^\dagger$ Deceased}

\section{Introduction}
\label{sec:Introduction}

Supersymmetric backgrounds of supergravity theories have long been
studied through their \emph{Killing superalgebras}. These are Lie
superalgebras whose odd part is spanned by the Killing spinors and
whose even part contains the Killing vectors obtained by squaring
them. The Killing superalgebra was introduced as a device to read off
the isometry supergroups of brane near-horizon geometries
\cite{Gauntlett:1998kc,Figueroa-OFarrill:1999klq}. It was later shown
to exist for arbitrary supersymmetric backgrounds of eleven- and
ten-dimensional supergravity
\cite{Figueroa-OFarrill:2004qhu,Figueroa-OFarrill:2007omz}. Through
the homogeneity theorem, which says that backgrounds preserving more
than half of the supersymmetry are locally homogeneous
\cite{Figueroa-OFarrill:2012kws,Figueroa-OFarrill:2013qzh}, it became
the natural invariant with which to classify highly supersymmetric
backgrounds.

A decade ago it was observed that the Killing superalgebra of a
supersymmetric background of eleven-dimensional supergravity is a
filtered subdeformation of the Poincaré superalgebra
\cite{Figueroa-OFarrill:2015rfh,Figueroa-O'Farrill:2015utu,Figueroa-OFarrill:2016khp}.
Such filtered deformations are governed by the generalised Spencer
cohomology of Cheng and Kac \cite{Cheng:1998hgt}, and in particular by
the group $H^{2,2}(\fp_-,\fp)$. In eleven dimensions, the relevant
Spencer cocycle encodes precisely the gravitino variation of the
supergravity theory, and classifying filtered deformations recovers
the known maximally supersymmetric backgrounds
\cite{Figueroa-OFarrill:2002ecq}. In lower dimensions, where there is
often more than one supergravity theory with a given amount of
supersymmetry, the same calculation does something new: it predicts a
Killing spinor equation from the Poincaré superalgebra alone,
without input from a supergravity Lagrangian. This was carried out in
four \cite{deMedeiros:2016srz}, six \cite{deMedeiros:2018ooy} and five
\cite{Beckett:2021cwx} dimensions. In each case one recovers the
Killing spinor equations of known (often off-shell) supergravity
theories, together with further branches of geometries that are better
interpreted as backgrounds for rigidly supersymmetric field theories
in curved space
\cite{Festuccia:2011ws,Dumitrescu:2012ha,Cassani:2012ri}.
Kaluza--Klein reductions of the maximally supersymmetric
five-dimensional backgrounds give four-dimensional lorentzian
manifolds with $\eN=1$ supersymmetry whose supersymmetry algebra is
not a filtered deformation of a graded subalgebra of any
four-dimensional Poincaré superalgebra. It is instead a subalgebra
of a filtered deformation of a graded subalgebra of the
five-dimensional Poincaré superalgebra
\cite{Figueroa-OFarrill:2022zdh}. The framework has since been placed
on a general footing, for arbitrary dimension, signature and spinor
module and for generalised spin structures
\cite{Beckett:2024loh,Beckett:2024msc,Beckett:2025ueo}, and worked out
explicitly in two dimensions \cite{Beckett:2024qxu}. A closely
parallel programme, which characterises the symmetries of supergravity
backgrounds as isometries of curved superspace, has been developed by
Kuzenko and collaborators \cite{Kuzenko:2012vd,Kuzenko:2019tys}.

Three dimensions is a natural place to test these ideas. On the one
hand, gravity in three dimensions has no local degrees of freedom and
three-dimensional supergravity comes in a rich variety of
$\eN$-extended forms \cite{Achucarro:1986uwr}. Off-shell formulations
of $\eN$-extended Poincaré supergravity are known
\cite{Kuzenko:2011xg}, and the off-shell $\eN=2$ theories come in two
inequivalent minimal versions, the $(1,1)$ and $(2,0)$ cosmological
Poincaré supergravities \cite{Alkac:2014hwa}. The general form of
the supersymmetric backgrounds of off-shell $(1,1)$ supergravity, i.e.
those admitting at least one Killing spinor, was determined in
\cite{Deger:2013yla}, where supersymmetric warped $\AdS_3$ solutions
of the topologically massive theory were also found. On the other
hand, rigid supersymmetry on curved three-manifolds has been studied
extensively, both in riemannian \cite{Closset:2012ru} and lorentzian
\cite{Hristov:2013spa} signature, and the rigid supersymmetric
backgrounds of $\eN=2$ supergravity in lorentzian signature were
analysed in \cite{Knodel:2015byb}. More recently, the maximally
supersymmetric backgrounds of three-dimensional $\eN=4$ supergravity
have been classified using superspace methods \cite{Kuzenko:2025lnq}.
To our knowledge, however, the Spencer cohomology of the
$\eN$-extended Poincaré superalgebra in three dimensions has not
been computed, and the corresponding Killing superalgebras have not
been studied from this point of view. This is the purpose of the
present paper.

Our results are as follows. We compute $H^{2,2}(\hat\fp_-,\hat\fp)$
for the $\eN$-extended Poincaré superalgebra $\hat\fp$ in three
dimensions, with R-symmetry $\fso(E)$, and also $H^{2,2}(\fp_-,\fp)$
with trivial R-symmetry. With R-symmetry, the answer is $(\wedge^1 V
\otimes \wedge^2 E) \oplus (\wedge^0 V \otimes \odot^2 E) \oplus
(\wedge^0 V \otimes \wedge^4 E)$ for all $\eN$. Without R-symmetry, it
is nonzero only for $\eN \leq 2$. The cohomology prescribes a Killing
spinor equation on a lorentzian spin three-manifold. For $\eN=2$, the
R-invariant Killing spinor equation coincides with that of the $(2,0)$
theory, while the Killing spinor equation without R-symmetry coincides
with that of the $(1,1)$ theory \cite{Alkac:2014hwa}. We then
determine the conditions for maximal supersymmetry and classify the
maximally supersymmetric backgrounds for $\eN=1$ and $\eN=2$, up to
local isometry. The locally conformally flat ones are $\AdS_3$,
$\RR^{1,2}$, $\RR\times S^2$, $\AdS_2\times\RR$ and a
three-dimensional Cahen--Wallach space. The ones which are not locally
conformally flat are all lorentzian Lie groups with left-invariant
metrics: $SU(2)$, the Heisenberg group and $\RR^+\times \Aff^+(1)$.
One of them, which arises when the one-form $B$ is null, does not
appear in \cite{Knodel:2015byb}. Finally, we show that the Killing
spinors generate a Killing superalgebra for $\eN=1$ and for $\eN=2$
without R-symmetry. For $\eN=2$ with R-symmetry, they generate a
Killing superalgebra provided the one-form $b$ in the Killing spinor
equation is divergence-free, $\nabla_\mu b^\mu =0$, which is automatic
for maximally supersymmetric backgrounds. In the R-symmetric case we
find that the bracket of two Killing spinors can be taken to lie in
the Killing vectors alone, except for the maximally supersymmetric
$\AdS_3$ background, where the R-symmetry necessarily appears in the
odd-odd bracket.

Three dimensions has one further peculiarity. In dimension at most
three, the nested bracket of three supercharges in a Poincaré
superalgebra need not vanish, and the Poincaré superalgebras with
this property can be characterised in terms of embedding superalgebras
and triple systems \cite{deMedeiros:2024oir}. In this paper we
restrict to the Poincaré superalgebras in which the odd-odd bracket
takes values in the translations, as is standard. Extending the
analysis to these more general Poincaré superalgebras, and to the
non-relativistic supersymmetric three-manifolds of
\cite{Bergshoeff:2020baa}, are natural problems for the future.

This paper is organised as follows. In Section~\ref{sec:Preliminaries}
we set up our conventions for the $\eN$-extended Poincaré
superalgebra in three dimensions. In
Section~\ref{sec:SpencerCohomology} we compute the relevant Spencer
cohomology, with and without R-symmetry. In
Section~\ref{sec:KillingSpinorEquations} we use it to define Killing
spinor equations and compare them with those of off-shell
supergravity. In Section~\ref{sec:MaximallySupersymmetricBackgrounds}
we derive the conditions for maximal supersymmetry and classify the
maximally supersymmetric backgrounds for $\eN=1$ and $\eN=2$. In
Section~\ref{sec:KillingSuperalgebras} we construct the corresponding
Killing superalgebras. Appendix~\ref{sec:BSquaredZero} treats the case
of a null one-form $B$, and Appendix~\ref{sec:LeftInvariantMetrics}
identifies the non-conformally-flat backgrounds with left-invariant
metrics on three-dimensional Lie groups.

\addtocontents{toc}{\protect\setcounter{tocdepth}{0}}

\section*{Note}

This was one of several papers in the years-long collaboration between
the second author with Paul de Medeiros which remained at various stages
of completion after Paul's untimely death.  The second author hereby
apologises for the delay in finishing this paper but, even belatedly,
he would like to honour in this way the memory of his friend.

\addtocontents{toc}{\protect\setcounter{tocdepth}{2}}

\section{Preliminaries}
\label{sec:Preliminaries}

Let $V$ denote a real three-dimensional vector space equipped with a lorentzian inner product $\eta$ and an orientation $\varepsilon \in \wedge^3 V^*$. We identify $V \cong V^*$ using $\eta$ and it will be convenient to define the isomorphisms $\flat : V \rightarrow V^*$ and $\sharp : V^* \rightarrow V$ such that
\begin{equation}\label{eq:FlatSharp}
v^\flat (w)= \eta (v,w)~, \quad \alpha (v) = \eta ( \alpha^\sharp ,v)~, 
\end{equation}
for all $v,w \in V$ and $\alpha \in V^*$. With respect to an $\eta$-orthonormal basis $e_\mu$ ($\mu =0,1,2$) on $V$, $( \eta_{\mu\nu} ) = {\mathrm{diag}} (-1,1,1)$ (whence $V\cong \RR^{1,2}$) and we define $\varepsilon$ by fixing $\varepsilon_{012} =1$. In addition, let $E$ denote a real $\eN$-dimensional vector space equipped with a euclidean inner product $\delta$. We identify $E \cong E^*$ using $\delta$. With respect to an orthonormal basis $e_i$ ($i =1,...,\eN$) on $E$, $( \delta_{ij} ) = \mathbb{1}$ (whence $E\cong \RR^{\eN}$). 

We define 
\begin{align}\label{eq:soLA}
\fso(V) &= \{ A \in \End V \; |\; \eta (Av,w) + \eta (v,Aw) = 0 ,\; \forall v,w \in V \}~, \nonumber \\ 
\fso(E) &= \{ K \in \End E \; |\; \delta (Ka,b) + \delta (a,Kb) = 0 ,\; \forall a,b \in E \}~, 
\end{align}
as Lie algebras with respect to the Lie bracket defined by taking commutators of endomorphisms.

The vector space ${\hat \fp}_{\bar 0} := \fso(V) \oplus V \oplus \fso(E)$ is a Lie algebra with respect to the following non-zero brackets 
\begin{equation}\label{eq:PoincareBrackets}
[A,B] = AB-BA~, \quad [A,v] = Av~, \quad [K,L] = KL-LK~, 
\end{equation}
for all $A,B \in \fso(V)$, $v \in V$ and $K,L\in \fso(E)$. The Lie subalgebra $\fp_{\bar 0} := \fso(V) \oplus V$ is the Poincaré algebra of $V$. The R-symmetry algebra here is $\fso(E)$.

The Clifford algebra $\Cl(V)$ is the real associative algebra generated by $V$ subject to the relation 
\begin{equation}\label{eq:CliffordRelation}
v^2 = \eta(v,v) 1~,
\end{equation}
for all $v\in V$, where $1$ is the identity element. As a real vector space, $\Cl(V) \cong \wedge^\bullet V = \oplus_{k=0}^3 \wedge^k V$. As a real associative algebra, $\Cl(V) \cong \Mat_2 (\RR) \oplus \Mat_2 (\RR)$. Each copy of $ \Mat_2 (\RR)$ acts on an eigenspace (with eigenvalue $\pm 1$) of the volume element $\varepsilon^\sharp = - e_0 \wedge e_1 \wedge e_2 \in \wedge^3 V$, which is both idempotent and central in $\Cl(V)$. 

Let $S$ denote the real two-dimensional irreducible representation of $\Cl(V)$ on which $\varepsilon^\sharp = -1$. It follows that $\End S \cong \Mat_2 (\RR)$ with its natural left action on $S \cong \RR^2$. The identity $1 \in \wedge^0 V$ is represented by $\mathbb{1} \in \End S$ while each $e_\mu \in \wedge^1 V$ is represented by a traceless matrix $\Gamma_\mu \in \End S$. Since $\varepsilon^\sharp = -1$ on $S$, we have $\wedge^3 V \cong \wedge^0 V$ and $\wedge^2 V \cong \wedge^1 V$ via Hodge duality, i.e.
\footnote{We define $\Gamma_{\mu\nu\rho} = \Gamma_{[ \mu} \Gamma_{\nu} \Gamma_{\rho ]}$ and $\Gamma_{\mu\nu} = \Gamma_{[ \mu} \Gamma_{\nu ]}$, where square brackets around indices denotes skewsymmetrisation with weight one. Elsewhere we will also use round brackets around indices to denote symmetrisation with weight one.}
\begin{equation}\label{eq:Gamma23}
\Gamma_{\mu\nu\rho} = \varepsilon_{\mu\nu\rho} \mathbb{1}~, \quad \Gamma_{\mu\nu} = \varepsilon_{\mu\nu\rho} \Gamma^\rho~.
\end{equation}

To any $A \in \fso(V)$ we can assign a bivector $\omega_A \in \wedge^2 V$ such that 
\begin{equation}\label{eq:soVBivector}
Av = - \iota_{v^\flat} \omega_A~,
\end{equation}
for all $v\in V$. This defines a vector space isomorphism $\fso(V) \cong \wedge^2 V$ that we shall often utilise in the forthcoming calculations. Relative to the basis $e_\mu$ on $V$, any $A \in \fso(V)$ has $A e_\mu = A^\nu{}_\mu e_\nu$ and the bivector $\omega_A = \half A^{\mu\nu} e_\mu \wedge e_\nu$, where $A^{\mu\nu} := A^\mu{}_\rho \eta^{\rho\nu} = - A^{\nu\mu}$. It follows that the linear map
\begin{align}\label{eq:SpinorRep}
\sigma : \fso(V) &\rightarrow \End S \nonumber \\ 
A &\mapsto \half \omega_A~, 
\end{align}
defines $S$ as the spinor representation of $\fso(V)$.

We can and will equip $S$ with a nondegenerate bilinear form $\langle -,- \rangle$ obeying 
\begin{equation}\label{eq:BilinearForm}
\langle s , s^\prime \rangle = - \langle s^\prime , s \rangle \; , \quad \langle s , \Gamma_\mu s^\prime \rangle = \langle s^\prime , \Gamma_\mu s \rangle~,
\end{equation}
for all $s , s^\prime \in S$. Up to a scale, $\langle -,- \rangle$ can be identified with the canonical symplectic form on $\RR^2$. This extra structure prescribes an isomorphism between $S$ and its dual $S^*$, as real vector spaces. Let us henceforth write $\bar{s} := \langle s , - \rangle \in S^*$, for any $s \in S$. For any $s , s^\prime \in S$, $s {\bar s^\prime}$ can be decomposed, as an endomorphism of $S$, in terms of the basis elements $\mathbb{1}$ and $\Gamma_\mu$ to yield a useful Fierz identity:  
\begin{equation}\label{eq:FierzS}
s {\bar s^\prime} = \half (  ( {\bar s^\prime} s ) \mathbb{1} + ( {\bar s^\prime} \Gamma^\mu s ) \Gamma_\mu )~.
\end{equation}
Indeed, as $\fso(V)$-modules, we have the isomorphisms
\begin{equation}\label{eq:SS}
\wedge^2 S \cong \wedge^0 V \cong \RR~, \quad {\odot^2 S} \cong \wedge^1 V \cong V~.
\end{equation}

Now let us define ${\hat S} = S \otimes E$. The following non-zero brackets
\begin{equation}\label{eq:PoincareRepS}
[ A , {\hat s} ] = \sigma(A) {\hat s}~,  \quad [ K , {\hat s} ] = K {\hat s}~,
\end{equation}
for all $A \in \fso(V)$, ${\hat s} \in {\hat S}$ and $K \in \fso(E)$, define ${\hat S}$ as a representation of ${\hat \fp}_{\bar 0}$ (i.e. ${\hat s}$ is in the spinor representation of $\fso(V)$, the trivial representation of $V$ and the defining representation of $\fso(E)$).

With respect to the orthonormal basis $e_i$ on $E$, any ${\hat s} \in {\hat S}$ can written ${\hat s} = s^i e_i$, in terms of $\eN$ elements $s^i \in S$. For any $s^i, s^j \in S$, the Fierz identity \eqref{eq:FierzS} implies
\begin{equation}\label{eq:FierzHatS}
s^i {\bar s^j} = \half (  ( {\bar s^j} s^i ) \mathbb{1} + ( {\bar s^j} \Gamma^\mu s^i ) \Gamma_\mu )~.
\end{equation}

For later convenience, let us define
\begin{equation}\label{eq:BilinearPhiXi}
\varphi ({\hat s},{\hat s}^\prime )^{ij} = {\bar s^i} {s^\prime}^j~, \quad \xi({\hat s},{\hat s}^\prime )^{\mu\, ij} = {\bar s^i} \Gamma^\mu {s^\prime}^j~,
\end{equation}
for all ${\hat s}, {\hat s}^\prime \in {\hat S}$. From \eqref{eq:BilinearForm}, it follows that 
\begin{equation}\label{eq:BilinearPhiXiSym}
\varphi ({\hat s},{\hat s}^\prime )^{ij} = - \varphi ({\hat s}^\prime ,{\hat s})^{ji}~, \quad \xi ({\hat s},{\hat s}^\prime )^{\mu\, ij} = \xi ({\hat s}^\prime ,{\hat s} )^{\mu\, ji}~,
\end{equation}
for all ${\hat s}, {\hat s}^\prime \in {\hat S}$. As bilinear maps, we can therefore think of 
\begin{equation}\label{eq:BilinearMapPhiXi}
\varphi : \wedge^2 {\hat S} \oplus \odot^2 {\hat S} \rightarrow \odot^2 E \oplus \wedge^2 E~, \quad \xi : \wedge^2 {\hat S} \oplus \odot^2 {\hat S} \rightarrow V \otimes ( \wedge^2 E \oplus \odot^2 E)~, 
\end{equation}
which define isomorphisms
\begin{align}\label{eq:HatSHatS}
\wedge^2 {\hat S} &\cong ( \wedge^2 S \otimes \odot^2 E ) \oplus ( {\odot^2 S} \otimes \wedge^2 E ) \cong \odot^2 E \oplus ( V \otimes \wedge^2 E )~, \nonumber \\
\odot^2 {\hat S} &\cong ( \odot^2 S \otimes \odot^2 E ) \oplus ( \wedge^2 S \otimes \wedge^2 E ) \cong ( V \otimes \odot^2 E ) \oplus \wedge^2 E~,
\end{align}
as modules of $\fso(V) \oplus \fso(E)$.

It will, on occasion, be convenient to break up the part of $\xi$ which acts on $\odot^2 {\hat S}$ into traceful and traceless pieces in $\odot^2 E$. To this end, we define
\begin{equation}\label{eq:KappaTildeXi} 
\kappa ({\hat s},{\hat s}^\prime )^\mu = \delta_{ij} \, \xi ({\hat s},{\hat s}^\prime )^{\mu\, ij}~, \quad {\tilde \xi} ({\hat s},{\hat s}^\prime )^{\mu\, ij} = \xi ({\hat s},{\hat s}^\prime )^{\mu\, ij} - \tfrac{1}{\eN} \delta^{ij} \, \kappa ({\hat s},{\hat s}^\prime )^\mu~,
\end{equation}
for all ${\hat s}, {\hat s}^\prime \in {\hat S}$. 

Since $\kappa : \odot^2 {\hat S} \rightarrow V$ is equivariant under the action of ${\hat \fp}_{\bar 0}$ on ${\hat S}$ defined by \eqref{eq:PoincareRepS}, and the ideal $V \lhd {\hat \fp}_{\bar 0}$ acts trivially on ${\hat S}$, by defining the bracket   
\begin{equation}\label{eq:PoincareOddOdd}
[ {\hat s} , {\hat s}^\prime ] = \kappa ({\hat s},{\hat s}^\prime )~,
\end{equation}
for all ${\hat s}, {\hat s}^\prime \in {\hat S}$, we obtain a Lie superalgebra ${\hat \fp}$ with even part ${\hat \fp}_{\bar 0}$ and odd part ${\hat \fp}_{\bar 1} := {\hat S}$, whose brackets are given by \eqref{eq:PoincareBrackets}, \eqref{eq:PoincareRepS} and \eqref{eq:PoincareOddOdd}. We shall refer to ${\hat \fp}$ as the $\eN$-extended Poincaré superalgebra. 

If $E$ can be thought of as a real orthogonal representation of some Lie subalgebra $\fr < \fso(E)$, then one can also obtain a Lie superalgebra via the construction we have outlined above (i.e. by simply replacing $\fso(E)$ with $\fr$ in ${\hat \fp}_{\bar 0}$ and having $\fr$ act on ${\hat \fp}_{\bar 1}$ in the orthogonal representation $E$). One should think of this Lie superalgebra as the $\eN$-extended Poincaré superalgebra with a non-maximal R-symmetry $\fr$. For the trivial case of $\fr =0$, we will denote the $\eN$-extended Poincaré superalgebra by $\fp$, i.e. $\fp_{\bar 0} = \fso(V) \oplus V$ and $\fp_{\bar 1} = {\hat S}$.   
 
\section{Spencer cohomology}
\label{sec:SpencerCohomology}

Let us now assign a $\ZZ$-grading to ${\hat \fp}$ such that ${\hat \fp} = {\hat \fp}_{-2} \oplus {\hat \fp}_{-1} \oplus {\hat \fp}_0$, where ${\hat \fp}_{-2} := V$, ${\hat \fp}_{-1} := {\hat S}$ and ${\hat \fp}_0 := \fso(V) \oplus \fso(E)$. The negatively graded part of ${\hat \fp}$ is ${\hat \fp}_- := {\hat \fp}_{-2} \oplus {\hat \fp}_{-1}$.

The space of $p$-cochains  in our Spencer complex is $C^p ( {\hat \fp}_- , {\hat \fp} ) = \Hom ( \wedge^p {\hat \fp}_- , {\hat \fp} )$, where $\wedge$ is to be construed in the super sense. Inside the full complex $C^\bullet ( {\hat \fp}_- , {\hat \fp} ) = \oplus_{p=0}^\infty C^p ( {\hat \fp}_- , {\hat \fp} )$ we have a subcomplex $C^{d,\bullet} ( {\hat \fp}_- , {\hat \fp} )$ consisting of all cochains in degree $d$. 

The Spencer differential $\partial : C^{d,p} ( {\hat \fp}_- , {\hat \fp} ) \rightarrow C^{d,p+1} ( {\hat \fp}_- , {\hat \fp} )$ is the Chevalley-Eilenberg differential for the Lie superalgebra ${\hat \fp}_- $ relative to the adjoint action on its module ${\hat \fp}$.

Our first task is to calculate the cohomology of the Spencer complex

\begin{equation}\label{eq:22Complex}
C^{2,1} ( {\hat \fp}_- , {\hat \fp} ) \overset{\partial}{\longrightarrow} C^{2,2} ( {\hat \fp}_- , {\hat \fp} ) \overset{\partial}{\longrightarrow} C^{2,3} ( {\hat \fp}_- , {\hat \fp} )~,
\end{equation}
where
\begin{align}\label{eq:22Spaces}
C^{2,1} ( {\hat \fp}_- , {\hat \fp} ) &= \Hom ( V, \fso(V) \oplus \fso(E) )~, \nonumber \\ 
C^{2,2} ( {\hat \fp}_- , {\hat \fp} ) &= \Hom ( \wedge^2 V, V ) \oplus \Hom ( V\otimes {\hat S} , {\hat S} )\oplus \Hom ( \odot^2 {\hat S} , \fso(V) \oplus \fso(E) )~, \\
C^{2,3} ( {\hat \fp}_- , {\hat \fp} ) &= \Hom ( V \otimes \odot^2 {\hat S} , V )\oplus \Hom ( \odot^3 {\hat S} , {\hat S} )~. \nonumber
\end{align}

For any $\lambda \in \Hom ( V, \fso(V) )$ and $\mu \in \Hom ( V, \fso(E) )$, the action of $\partial$ on $\lambda + \mu \in C^{2,1} ( {\hat \fp}_- , {\hat \fp} )$ is given by 
\begin{align}\label{eq:21Differential}
\partial ( \lambda + \mu ) (v,w) &= \lambda_v  w - \lambda_w  v \in V~, \nonumber \\ 
\partial ( \lambda + \mu ) (v,{\hat s}) &= \half \omega_{\lambda_v} {\hat s} + \mu_v {\hat s} \in {\hat S}~, \\
\partial ( \lambda + \mu ) ({\hat s},{\hat s}) &= - \lambda_{\kappa ({\hat s},{\hat s})} - \mu_{\kappa ({\hat s},{\hat s})} \in \fso(V) \oplus \fso(E)~, \nonumber
\end{align}
for all $v,w \in V$ and ${\hat s} \in {\hat S}$.

For any $\alpha \in \Hom ( \wedge^2 V, V )$, $\beta \in \Hom ( V\otimes {\hat S} , {\hat S} )$, $\gamma \in \Hom ( \odot^2 {\hat S} , \fso(V) )$ and $\rho \in \Hom ( \odot^2 {\hat S} , \fso(E) )$, the action of $\partial$ on $\alpha + \beta + \gamma + \rho \in C^{2,2} ( {\hat \fp}_- , {\hat \fp} )$ is given by 
\begin{align}\label{eq:22Differential}
\partial ( \alpha + \beta + \gamma + \rho ) (v,{\hat s},{\hat s}) &= -\alpha ( \kappa ({\hat s},{\hat s}) , v) -2 \kappa ( \beta_v {\hat s} , {\hat s} ) - \gamma ({\hat s},{\hat s}) v \in V~, \nonumber \\ 
\partial ( \alpha + \beta + \gamma + \rho ) ({\hat s},{\hat s},{\hat s}) &= - 3\beta_{\kappa ({\hat s},{\hat s})} {\hat s} - \tfrac{3}{2} \omega_{\gamma({\hat s},{\hat s})} {\hat s} - 3\rho({\hat s},{\hat s}) {\hat s} \in {\hat S}~, 
\end{align}
for all $v \in V$ and ${\hat s} \in {\hat S}$.

The cohomology group we wish to compute is 
\begin{equation}\label{eq:22Cohomology}
H^{2,2} ( {\hat \fp}_- , {\hat \fp} ) = \frac{\ker \partial : C^{2,2} ( {\hat \fp}_- , {\hat \fp} ) \rightarrow C^{2,3} ( {\hat \fp}_- , {\hat \fp} )}{\partial C^{2,1} ( {\hat \fp}_- , {\hat \fp} )}~.
\end{equation}
The task of solving the two cocycle conditions: 
\begin{align}
\alpha ( \kappa ({\hat s},{\hat s}) , v) + 2 \kappa ( \beta_v {\hat s} , {\hat s} ) + \gamma ({\hat s},{\hat s}) v  &= 0~, \label{eq:22CocycleCondition1} \\ 
\beta_{\kappa ({\hat s},{\hat s})} {\hat s} + \half \omega_{\gamma({\hat s},{\hat s})} {\hat s} + \rho({\hat s},{\hat s}) {\hat s} &= 0~, \label{eq:22CocycleCondition2}
\end{align}
for $H^{2,2} ( {\hat \fp}_- , {\hat \fp} )$ can be ameliorated somewhat by choosing appropriate coboundaries to represent our cochains. From the first line in \eqref{eq:21Differential}, it is evident that $\partial :  \Hom ( V, \fso(V) ) \rightarrow \Hom ( \wedge^2 V, V )$ defines an isomorphism. Consequently, we can use $\lambda \in \Hom ( V, \fso(V) )$ to set $\alpha \in \Hom ( \wedge^2 V, V )$ equal to zero in $H^{2,2} ( {\hat \fp}_- , {\hat \fp} )$.

To proceed with the calculation, we need to break $\beta \in \Hom ( V\otimes {\hat S} , {\hat S} )$, $\gamma \in \Hom ( \odot^2 {\hat S} , \fso(V) )$ and $\rho \in \Hom ( \odot^2 {\hat S} , \fso(E) )$ up into irreducible representations. This can be partially accomplished using \eqref{eq:HatSHatS}, from which it follows that
\begin{align}\label{eq:22CochainDecomp}
\Hom ( V\otimes {\hat S} , {\hat S} ) &\cong ( V \otimes \End E ) \oplus ( V \otimes V \otimes \End E )~, \nonumber \\ 
\Hom ( \odot^2 {\hat S} , \fso(V) ) &\cong ( V \otimes \wedge^2 V \otimes \odot^2 E ) \oplus ( \wedge^2 V \otimes  \wedge^2 E )~, \\
\Hom ( \odot^2 {\hat S} , \fso(E) ) &\cong ( V \otimes  \odot^2 E \otimes \wedge^2 E ) \oplus ( \wedge^2 E \otimes \wedge^2 E )~, \nonumber
\end{align}
as modules of $\fso(V) \oplus \fso(E)$. We therefore write $\beta = \beta^{(0)} + \beta^{(1)}$, with $\beta^{(0)} \in V \otimes \End E$ and $\beta^{(1)} \in V \otimes V \otimes \End E$, $\gamma = \gamma^{(0)} + \gamma^{(1)}$, with $\gamma^{(0)} \in \wedge^2 V \otimes  \wedge^2 E$ and $\gamma^{(1)} \in V \otimes \wedge^2 V \otimes \odot^2 E$, and $\rho = \rho^{(0)} + \rho^{(1)}$, with $\rho^{(0)} \in  \wedge^2 E \otimes \wedge^2 E$ and $\rho^{(1)} \in V \otimes  \odot^2 E \otimes \wedge^2 E$. 

\subsection{First cocycle condition}
\label{sec:FirstCocycleCondition}

In components, the first cocycle condition \eqref{eq:22CocycleCondition1} (with $\alpha =0$) reads
\footnote{Since repeated Latin indices are contracted with the Kronecker-$\delta$, i.e. merely summed over, we prefer not to add further clutter in our equations by raising and lowering them explicitly.}
\begin{align}\label{eq:22CocycleCondition1Components1}
0 &= 2 {\bar s}^i \Gamma_\mu ( \beta^{(0)\, ij}_\nu \mathbb{1} + \beta^{(1)\, ij}_{\nu\rho} \Gamma^\rho ) s^j + \half \gamma^{(0)\, [ij]}_{[\mu\nu ]} \varphi({\hat s},{\hat s})^{ij} + \half \gamma^{(1)\, (ij)}_{\rho [\mu\nu ]} \xi({\hat s},{\hat s})^{\rho\, ij}~, \nonumber \\ 
&= ( 2 \beta^{(1)\, [ij]}_{\nu\mu} + \half \gamma^{(0)\, [ij]}_{[\mu\nu ]} ) \varphi({\hat s},{\hat s})^{ij} + ( 2 \eta_{\mu\rho} \beta^{(0)\, (ij)}_\nu - 2 \varepsilon_{\mu\rho}{}^\sigma  \beta^{(1)\, (ij)}_{\nu\sigma} + \half \gamma^{(1)\, (ij)}_{\rho [\mu\nu ]} ) \xi({\hat s},{\hat s})^{\rho\, ij}~.  
\end{align}
The equation above is satisfied for all ${\hat s} \in {\hat S}$ if and only if 
\begin{equation}\label{eq:22CocycleCondition1Components2}
\half \gamma^{(0)\, [ij]}_{[\mu\nu ]} =  -2 \beta^{(1)\, [ij]}_{\nu\mu}~, \quad \half \gamma^{(1)\, (ij)}_{\rho [\mu\nu ]}  = - 2 \eta_{\mu\rho} \beta^{(0)\, (ij)}_\nu + 2 \varepsilon_{\mu\rho}{}^\sigma  \beta^{(1)\, (ij)}_{\nu\sigma}~.
\end{equation}
Symmetrising $(\mu\nu )$ in the first equation in \eqref{eq:22CocycleCondition1Components2} implies $\beta^{(1)\, [ij]}_{(\nu\mu )} =0$. Symmetrising $(\mu\nu\rho )$ in the second equation in \eqref{eq:22CocycleCondition1Components2}, and then contracting with $\eta^{\nu\rho}$ implies $ \beta^{(0)\, (ij)}_\mu =0$. Substituting this back into the second equation in \eqref{eq:22CocycleCondition1Components2} before symmetrising $(\mu\nu )$ and then contracting with $\varepsilon^{\rho\mu\tau}$ implies $\beta^{(1)\, (ij)}_{\nu\tau} = \eta_{\nu\tau} C^{ij}$, where $C^{ij} := \tfrac{1}{3} \eta^{\mu\rho}\beta^{(1)\, (ij)}_{\mu\rho}$. What remains in \eqref{eq:22CocycleCondition1Components2} are the conditions
\begin{equation}\label{eq:22CocycleCondition1Components3}
\half \gamma^{(0)\, [ij]}_{[\mu\nu ]} =  2 \beta^{(1)\, [ij]}_{[\mu\nu ]}~, \quad \half \gamma^{(1)\, (ij)}_{\rho [\mu\nu ]}  = - 2 \varepsilon_{\rho\mu\nu} C^{ij}~.
\end{equation} 
To simplify the notation for the remaining data, let $\Lambda_\mu^{ij} := \beta^{(0)\, [ij]}_\mu$ and $B_\mu^{ij} := \half \varepsilon_{\mu}{}^{\nu\rho} \beta^{(1)\, [ij]}_{[\nu\rho ]}$. 

In summary, we have solved \eqref{eq:22CocycleCondition1} and fixed
\begin{align}\label{eq:22CocycleCondition1Solution}
\beta_\mu^{ij} &= \beta^{(0)\, ij}_\mu \mathbb{1} + \beta^{(1)\, ij}_{\mu\nu} \Gamma^\nu = \Lambda_\mu^{ij} \mathbb{1} + \varepsilon_{\mu}{}^{\nu\rho} B_\nu^{ij} \Gamma_\rho + C^{ij} \Gamma_\mu~, \nonumber \\ 
\gamma({\hat s},{\hat s})_{\mu\nu}&=  \half \gamma^{(0)\, [ij]}_{[\mu\nu ]} \varphi({\hat s},{\hat s})^{ij} + \half \gamma^{(1)\, (ij)}_{\rho [\mu\nu ]} \xi({\hat s},{\hat s})^{\rho\, ij} = -2 \varepsilon_{\mu\nu}{}^\rho ( B_\rho^{ij} \varphi({\hat s},{\hat s})^{ij} + C^{ij} \xi({\hat s},{\hat s})_\rho^{ij} )~,  
\end{align}
for all ${\hat s} \in {\hat S}$, in terms of the data $\Lambda , B \in V \otimes \wedge^2 E$ and $C \in \odot^2 E$. 

\subsection{Second cocycle condition}
\label{sec:SecondCocycleCondition}

In components, the second cocycle condition \eqref{eq:22CocycleCondition2} reads
\begin{align}\label{eq:22CocycleCondition2Components1}
0 =&\; \kappa({\hat s},{\hat s})^\mu \beta_\mu^{ij} s^j + \tfrac{1}{4} \gamma({\hat s},{\hat s})_{\mu\nu} \Gamma^{\mu\nu} s^i + \rho({\hat s},{\hat s})^{[ij]} s^j~, \nonumber \\ 
=&\; \kappa({\hat s},{\hat s})^\mu ( \Lambda_\mu^{ij} \mathbb{1} + \varepsilon_{\mu}{}^{\nu\rho} B_\nu^{ij} \Gamma_\rho + C^{ij} \Gamma_\mu ) s^j + ( B_\mu^{jk} \varphi({\hat s},{\hat s})^{jk} + C^{jk} \xi({\hat s},{\hat s})_\mu^{jk} ) \Gamma^\mu s^i \nonumber \\
&+ \half ( \rho^{(0)\, [kl][ij]} \varphi({\hat s},{\hat s})^{kl} + \rho^{(1)\, (kl)[ij]}_\mu \xi({\hat s},{\hat s})^{\mu\, kl} ) s^j~, 
\end{align}
using \eqref{eq:22CocycleCondition1Solution} in the second equality.

Since \eqref{eq:22CocycleCondition2Components1} must be solved for all ${\hat s} \in {\hat S}$, it can be polarised for any three ${\hat s}, {\hat s^\prime}, {\hat s^{\prime\prime}} \in {\hat S}$ by symmetrising over all three inputs. Setting ${\hat s} = {\hat s^\prime}$ then gives a condition involving an endomorphism of ${\hat S}$ which must annihilate all ${\hat s^{\prime\prime}} \in {\hat S}$. The only way this can happen is if the endomorphism itself vanishes identically, and does so for all ${\hat s} \in {\hat S}$. This condition says that
\begin{align}\label{eq:22CocycleCondition2Components2}
0 =&\; \kappa({\hat s},{\hat s})^\mu ( \Lambda_\mu^{ij} \mathbb{1} + \varepsilon_{\mu}{}^{\nu\rho} B_\nu^{ij} \Gamma_\rho + C^{ij} \Gamma_\mu ) + 2 ( \Lambda_\mu^{ik} \mathbb{1} + \varepsilon_{\mu}{}^{\nu\rho} B_\nu^{ik} \Gamma_\rho + C^{ik} \Gamma_\mu )  s^k {\bar s}^j \Gamma^\mu \nonumber \\
&+  ( B_\mu^{kl} \varphi({\hat s},{\hat s})^{kl} + C^{kl} \xi({\hat s},{\hat s})_\mu^{kl} ) \Gamma^\mu \delta^{ij} + 2 \Gamma^\mu s^i {\bar s}^k ( B_\mu^{kj} \mathbb{1} + C^{kj} \Gamma_\mu )\nonumber \\
&+ \half ( \rho^{(0)\, [kl][ij]} \varphi({\hat s},{\hat s})^{kl} + \rho^{(1)\, (kl)[ij]}_\mu \xi({\hat s},{\hat s})^{\mu\, kl} )  \mathbb{1} + s^k {\bar s}^l ( \rho^{(0)\, [lj][ik]} \mathbb{1} + \rho^{(1)\, (lj)[ik]}_\mu \Gamma^\mu )~, 
\end{align}
for all ${\hat s} \in {\hat S}$. The Fierz identity \eqref{eq:FierzHatS} can be used to express the terms to the right in \eqref{eq:22CocycleCondition2Components2} in terms of $\varphi$ and $\xi$. After some simplification, one finds that \eqref{eq:22CocycleCondition2Components2} can be written
\begin{align}\label{eq:22CocycleCondition2Components3}
0 =&\; \varphi({\hat s},{\hat s})^{kl} ( 3 ( \delta^{il} C^{kj} - \delta^{jl} C^{ik} ) + \half \rho^{(0)\, [jl][ik]} + \half \rho^{(0)\, [kl][ij]} ) \mathbb{1} \nonumber \\
&\; + \varphi({\hat s},{\hat s})^{kl} (  \delta^{jl} ( - \Lambda_\mu^{ik} + 2 B_\mu^{ik} ) - \delta^{il} B_\mu^{jk} + \delta^{ij} B_\mu^{kl} - \half \rho^{(1)\, (jl)[ik]}_\mu ) \Gamma^\mu \nonumber \\
&\; + \xi({\hat s},{\hat s})^{\mu\, kl} ( \delta^{jl} ( \Lambda_\mu^{ik} + 2 B_\mu^{ik} ) + \delta^{kl} \Lambda_\mu^{ij} - \delta^{il} B_\mu^{jk} + \half \rho^{(1)\, (jl)[ik]}_\mu + \half \rho^{(1)\, (kl)[ij]}_\mu ) \mathbb{1} \nonumber \\
&\; + \xi({\hat s},{\hat s})_\mu^{kl} ( \delta^{ij} C^{kl} - \delta^{jl} C^{ik} - \delta^{il} C^{jk} + \delta^{kl} C^{ij} - \half \rho^{(0)\, [jl][ik]}  ) \Gamma^\mu \nonumber \\
&\; + \xi({\hat s},{\hat s})_\rho^{kl} ( \delta^{jl} \Lambda_\mu^{ik} + \delta^{kl} B_\mu^{ij} + \delta^{il} B_\mu^{jk} + \half \rho^{(1)\, (jl)[ik]}_\mu ) \varepsilon^{\mu\nu\rho} \Gamma_\nu~,
\end{align}
for all ${\hat s} \in {\hat S}$. 

Taking the trace of \eqref{eq:22CocycleCondition2Components3} implies that the bracketed terms in the first and third lines (projected respectively onto the $[kl]$ skewsymmetric and $(kl)$ symmetric parts) must vanish identically. Of the remaining traceless parts in \eqref{eq:22CocycleCondition2Components3}, the $[kl]$ skewsymmetric part of the bracketed terms in the second line and the $(kl)$ symmetric part of the bracketed terms in the fourth and fifth lines must also vanish identically, if \eqref{eq:22CocycleCondition2Components3} is to hold for all ${\hat s} \in {\hat S}$.

The conditions from the second, third and fifth lines in \eqref{eq:22CocycleCondition2Components3} imply
\begin{align}\label{eq:22CocycleCondition2Components4}
\half \rho^{(1)\, (jl)[ik]}_\mu - \half \rho^{(1)\, (jk)[il]}_\mu &= 2 \delta^{j[l} ( \Lambda_\mu^{k]i} - 2 B_\mu^{k]i} ) + 2 \delta^{i[l} B_\mu^{k]j} + 2 \delta^{ij} B_\mu^{kl}~, \nonumber \\
\half \rho^{(1)\, (jl)[ik]}_\mu + \half \rho^{(1)\, (jk)[il]}_\mu  + \rho^{(1)\, (kl)[ij]}_\mu  &= 2 \delta^{j(l} ( \Lambda_\mu^{k)i} + 2 B_\mu^{k)i} ) - 2 \delta^{kl} \Lambda_\mu^{ij} - 2 \delta^{i(l} B_\mu^{k)j}~, \\ 
\half \rho^{(1)\, (jl)[ik]}_\mu + \half \rho^{(1)\, (jk)[il]}_\mu  &= 2 \delta^{j(l} \Lambda_\mu^{k)i} - 2 \delta^{kl} B_\mu^{ij} + 2 \delta^{i(l} B_\mu^{k)j}~. \nonumber
\end{align}
Subtracting the third line from the second line in \eqref{eq:22CocycleCondition2Components4} fixes
\begin{equation}\label{eq:22CocycleCondition2Components5}
\half \rho^{(1)\, (kl)[ij]}_\mu =  \delta^{ik} B_\mu^{jl}  - \delta^{jk} B_\mu^{il} + \delta^{il} B_\mu^{jk}  - \delta^{jl} B_\mu^{ik} + \delta^{kl} ( - \Lambda_\mu^{ij} + B_\mu^{ij} )~.
\end{equation} 
It is a simple calculation to verify that \eqref{eq:22CocycleCondition2Components5} solves all three equations in \eqref{eq:22CocycleCondition2Components4} identically.

The conditions from the first and fourth lines in \eqref{eq:22CocycleCondition2Components3} imply
\begin{align}\label{eq:22CocycleCondition2Components6}
\half \rho^{(0)\, [jl][ik]} - \half \rho^{(0)\, [jk][il]} + \rho^{(0)\, [kl][ij]} &= - 6 ( \delta^{i[l} C^{k]j} - \delta^{j[l} C^{k]i} )~, \nonumber \\
\half \rho^{(0)\, [jl][ik]} + \half \rho^{(0)\, [jk][il]} &= 2 \delta^{ij} C^{kl} - 2 \delta^{j(l} C^{k)i} - 2 \delta^{i(l} C^{k)j} + 2 \delta^{kl} C^{ij}~. 
\end{align}
Adding the two equations in \eqref{eq:22CocycleCondition2Components6} implies
\begin{equation}\label{eq:22CocycleCondition2Components7}
\half \rho^{(0)\, [jl][ik]} + \half \rho^{(0)\, [kl][ij]}  = 2 \delta^{j(i} C^{l)k}  + 2 \delta^{k(i} C^{l)j} - 2 \delta^{il} C^{jk} - 2 \delta^{jk} C^{il}~.
\end{equation} 
Notice that all the terms in \eqref{eq:22CocycleCondition2Components7} except $\rho^{(0)\, [jl][ik]} $ are automatically invariant under simultaneously exchanging indices $i \leftrightarrow j$ and $k \leftrightarrow l$. Consequently, we get the constraint $\rho^{(0)\, [jl][ik]} = \rho^{(0)\, [ik][jl]}$ which tells us that $\rho^{(0)} \in \odot^2 ( \wedge^2 E )$. 

As a result, we can decompose $\rho^{(0)} = \Omega + \chi$, where $\Omega \in \wedge^4 E$ and $\chi$ has no four-form part (i.e. it obeys $\chi^{[ijkl]} = \chi^{i[jkl]} = 0$). Notice that the $\Omega$ part of $\rho^{(0)}$ disappears completely in both equations in \eqref{eq:22CocycleCondition2Components6} and is therefore unconstrained by the cocycle condition. On the other hand, the first condition in \eqref{eq:22CocycleCondition2Components6} fixes
\begin{equation}\label{eq:22CocycleCondition2Components8}
\half \chi^{ijkl} = \delta^{ik} C^{lj} - \delta^{il} C^{kj} - \delta^{jk} C^{li} + \delta^{jl} C^{ki}~.
\end{equation} 
It is a simple calculation to verify that \eqref{eq:22CocycleCondition2Components8} solves the other equation in \eqref{eq:22CocycleCondition2Components6} identically.

In summary, we have solved the final cocycle condition \eqref{eq:22CocycleCondition2} and fixed
\begin{align}\label{eq:22CocycleCondition2Solution}
\rho({\hat s},{\hat s})^{ij} &= \half \rho^{(0)\, [kl][ij]} \varphi({\hat s},{\hat s})^{kl} + \half \rho^{(1)\, (kl)[ij]}_\mu \xi({\hat s},{\hat s})^{\mu\, kl} \nonumber \\
&= ( 4 \delta^{k[i} C^{j]l} + \half \Omega^{ijkl} )\varphi({\hat s},{\hat s})^{kl} + ( 4 \delta^{k[i} B_\mu^{j]l}  + \delta^{kl} ( - \Lambda_\mu^{ij} + B_\mu^{ij} ) ) \xi({\hat s},{\hat s})^{\mu\, kl}~, 
\end{align}
for all ${\hat s} \in {\hat S}$, in terms of the data $C \in \odot^2 E$, $\Omega \in \wedge^4 E$ and $\Lambda , B \in V \otimes \wedge^2 E$.

It is worth noting at this point that, although we used the coboundary $\partial \lambda$ to set $\alpha =0$, we have not used the other coboundary $\partial \mu$ at all in solving the two cocycle conditions. Glancing back at \eqref{eq:21Differential}, we see that changing $\alpha + \beta + \gamma + \rho \mapsto \alpha + \beta + \gamma + \rho + \partial \mu$ in \eqref{eq:22CocycleCondition1Solution} and \eqref{eq:22CocycleCondition2Solution} is precisely the same as changing $\Lambda \mapsto \Lambda + \mu$ (keeping all the other data fixed). We could therefore use $\mu$ to simply set $\Lambda =0$, or possibly fix $\Lambda$ to be proportional to $B$. At any rate, $\Lambda$ is hereby eliminated as a piece of independent data in $H^{2,2} ( {\hat \fp}_- , {\hat \fp} )$.    

In conclusion, as representations of $\fso(V) \oplus \fso(E)$, we have proved that
\begin{equation}\label{eq:22CohomologySolution}
H^{2,2} ( {\hat \fp}_- , {\hat \fp} ) \cong ( \wedge^1 V \otimes \wedge^2 E ) \oplus ( \wedge^0 V \otimes \odot^2 E ) \oplus ( \wedge^0 V \otimes \wedge^4 E)~.
\end{equation}

\subsection{Trivial R-symmetry}
\label{sec:SpencerTrivialRsymmetry}

For the $\eN$-extended Poincaré superalgebra $\fp$ with trivial R-symmetry, we can use the calculation above to compute $H^{2,2} ( \fp_- , \fp )$. This is because it is essentially the same calculation, but for the omission of the $\fso(E)$ R-symmetry factors in \eqref{eq:22Spaces}. Consequently we must set both $\mu \in \Hom ( V, \fso(E) )$ and $\rho \in \Hom ( \odot^2 {\hat S} , \fso(E) )$ equal to zero in the calculation above. 

From \eqref{eq:22CocycleCondition2Solution}, if $\rho({\hat s},{\hat s}) =0$, for all ${\hat s} \in {\hat S}$, then we must fix 
\begin{align}\label{eq:RhoEqualsZero}
2 \delta^{k[i} C^{j]l} - 2 \delta^{l[i} C^{j]k} + \half \Omega^{ijkl}  &= 0~, \nonumber \\
2 \delta^{k[i} B_\mu^{j]l} + 2 \delta^{l[i} B_\mu^{j]k}  + \delta^{kl} ( - \Lambda_\mu^{ij} + B_\mu^{ij} ) &= 0~. 
\end{align}
Since $\mu$ is now absent, we cannot use it to fix $\Lambda$ in \eqref{eq:RhoEqualsZero}. Notice that both equations in \eqref{eq:RhoEqualsZero} are trivial for $\eN=1$, in which case $\Omega$, $B$, $\Lambda$ are all identically zero while $C$ is a scalar. Let us now assume that $\eN>1$.

Skewsymmetrising $[ijkl]$ in the first equation in \eqref{eq:RhoEqualsZero} implies $\Omega =0$. Contracting the remaining terms in this equation with $\delta^{jl}$ implies $(\eN-2) C^{ik} + \delta^{ik} C^{jj} =0$. Contracting again with $\delta^{ik}$ then implies $2 (\eN-1) C^{ii} = 0$. If $\eN>2$, these two equations therefore fix $C^{ij} =0$. If $\eN=2$, they both imply $C^{ii} =0$, which is sufficient to solve the first equation in \eqref{eq:RhoEqualsZero} in that case. 

Skewsymmetrising $[ijk]$ in the second equation in \eqref{eq:RhoEqualsZero} implies $\delta^{l[k} ( 3 B_\mu^{ij]}  - \Lambda_\mu^{ij]} ) = 0$. Contracting this equation with $\delta^{kl}$ implies $ (\eN - 2) ( 3 B_\mu^{ij}  - \Lambda_\mu^{ij} ) = 0$. If $\eN > 2$, this fixes $\Lambda_\mu^{ij} = 3 B_\mu^{ij}$ and the second equation in \eqref{eq:RhoEqualsZero} becomes $2 \delta^{k[i} B_\mu^{j]l} + 2 \delta^{l[i} B_\mu^{j]k}  -2 \delta^{kl} B_\mu^{ij} =0$. Contracting this equation with $\delta^{kl}$ implies $(\eN + 2) B_\mu^{ij} =0$, whence $B_\mu^{ij} =0$ for any $\eN>2$. If $\eN=2$, we can write $B_\mu^{ij} = B_\mu \varepsilon^{ij}$ and $\Lambda_\mu^{ij} = \Lambda_\mu \varepsilon^{ij}$, where $\varepsilon^{ij} = -\varepsilon^{ji}$ and $\varepsilon^{12} =1$. In that case the second equation in \eqref{eq:RhoEqualsZero} is equivalent to $\Lambda_\mu = - B_\mu$.

In conclusion, we have proved that
\begin{equation}\label{eq:22CohomologySolutionNoRsymmetry}
H^{2,2} ( \fp_- , \fp ) \cong 
\begin{cases}
\wedge^0 V \quad\quad\quad\quad\quad\quad\quad\quad\quad\quad\quad\quad\quad {\mbox{if $\eN=1$,}} \\
( \wedge^1 V \otimes \wedge^2 E ) \oplus ( \wedge^0 V \otimes \odot^2_0 E ) \quad\quad {\mbox{if $\eN=2$,}} \\
\; 0 \quad\quad\quad\quad\quad\quad\quad\quad\quad\quad\quad\quad\quad\quad\, {\mbox{if $\eN>2$,}}
\end{cases}
\end{equation}
where $\odot^2_0 E$ denotes the space of symmetric traceless tensors on $E$.

\section{Killing spinor equations}
\label{sec:KillingSpinorEquations}

Let $M$ denote a smooth oriented three-dimensional manifold equipped with a spin structure and a lorentzian metric $g$. In addition, let $\mathbb{S} \rightarrow M$ denote the associated spinor bundle with typical fibre $S$ and let ${\hat{\mathbb{S}}} \rightarrow M$ denote a real vector bundle with typical fibre ${\hat S}$ and structure group ${\mathrm{Sp}} (S) \times {\mathrm{O}}(E)$ (which preserves the symplectic form $\langle -,- \rangle \otimes \delta$ on ${\hat S}$ at each point in $M$).

We will use $\fX(M)$ to denote the space of vector fields on $M$, which we identify with the space of sections of the tangent bundle of $M$. Similarly, we will use ${\hat \fS}(M)$ to denote the space of $\eN$-extended spinor fields on $M$, which we identify with the space of sections of the vector bundle ${\hat{\mathbb{S}}} \rightarrow M$.

We will equip $\mathbb{S}$ with the spin connection $\nabla$, and ${\hat{\mathbb{S}}}$ with a connection ${\hat \nabla} = \nabla + A$. Locally $A \in \Omega^1 (M, \fso(E))$, and it should be thought of as an R-symmetry gauge field. In components, acting on any ${\hat \epsilon} \in {\hat \fS}(M)$, we have
\begin{equation}\label{eq:HatNablaComponents}
{\hat \nabla}_\mu \epsilon^i = \nabla_\mu \epsilon^i + A_\mu^{ij} \epsilon^j~.
\end{equation}
For any $\lambda \in \Omega^0 (M,{\mathrm{O}}(E))$, the transformations 
\begin{equation}\label{eq:RSymmetryGaugeTransformations}
{\hat \epsilon} \mapsto \lambda {\hat \epsilon}~, \quad A_\mu \mapsto - ( \partial_\mu \lambda ) \lambda^{-1} + \lambda A_\mu \lambda^{-1}~,
\end{equation}
imply ${\hat \nabla}_\mu {\hat \epsilon} \mapsto \lambda {\hat \nabla}_\mu {\hat \epsilon}$. Furthermore, the curvature
\begin{equation}\label{eq:FA}
F_{\mu\nu} = \partial_\mu A_\nu - \partial_\nu A_\mu + [ A_\mu , A_\nu ]~,
\end{equation}
of $A$ has the transformation $F_{\mu\nu} \mapsto \lambda F_{\mu\nu} \lambda^{-1}$. 

In addition to the data above, we would like to use the data which appeared in the Spencer cohomology group $H^{2,2} ( {\hat \fp}_- , {\hat \fp} )$ in \eqref{eq:22CohomologySolution} to define a Killing spinor equation. More precisely, it is the action of the cocycle $\beta$ in \eqref{eq:22CocycleCondition1Solution} (having used coboundaries $\partial \lambda$ and $\partial \mu$ to fix $\alpha =0$ and $\Lambda =0$) that we wish to identify with the action of ${\hat \nabla}$ on Killing spinors. 

Thus, any ${\hat \epsilon} \in {\hat \fS}(M)$ will be called a {\emph{Killing spinor}} if it obeys 
\begin{equation}\label{eq:KillingSpinorEquation}
\eD_\mu \epsilon^i := \nabla_\mu \epsilon^i + A_\mu^{ij} \epsilon^j - \varepsilon_{\mu}{}^{\nu\rho} B_\nu^{ij} \Gamma_\rho \epsilon^j - C^{ij} \Gamma_\mu \epsilon^j =0~,
\end{equation}
for some $B \in \Omega^1 (M, \wedge^2 E )$ and $C \in \Omega^0 (M, \odot^2 E )$. 

The interpretation in \eqref{eq:KillingSpinorEquation} of fixing coboundaries in the Spencer calculation is pretty clear: $\alpha =0$ means $\nabla$ is torsion-free, while $\Lambda =0$ has fixed the ambiguity in defining the R-symmetry gauge field $A$ up to an arbitrary element in $\Omega^1 (M, \fso(E))$. Keeping $\nabla$ torsion-free is fine but we would like to retain the freedom to redefine $A$ by adding to it a constant multiple of $B$---this being an alternative way of fixing the coboundary $\partial \mu$---at least for the purpose of comparing with known Killing spinor equations in the literature for off-shell Poincaré supergravity. 

Notice that \eqref{eq:KillingSpinorEquation} is invariant under the gauged R-symmetry transformations \eqref{eq:RSymmetryGaugeTransformations} provided
\begin{equation}\label{eq:RSymmetryGaugeTransformationsBackground}
g_{\mu\nu} \mapsto g_{\mu\nu}~, \quad B_{\mu} \mapsto \lambda B_\mu \lambda^{-1}~, \quad C \mapsto \lambda C \lambda^{-1}~.
\end{equation}
If the data $(M,g,F,B,C)$ admits a solution ${\hat \epsilon}$ of \eqref{eq:KillingSpinorEquation} then we will call it a {\emph{supersymmetric background}}. Clearly all supersymmetric backgrounds are covariant but not necessarily invariant under the gauged R-symmetry transformations \eqref{eq:RSymmetryGaugeTransformations} and \eqref{eq:RSymmetryGaugeTransformationsBackground}.

\subsection{R-invariant supersymmetric backgrounds}
\label{sec:RinvariantSupersymmetricBackgrounds}

Any supersymmetric background that {\emph{is}} invariant under \eqref{eq:RSymmetryGaugeTransformations} and \eqref{eq:RSymmetryGaugeTransformationsBackground} will be called an {\emph{R-invariant supersymmetric background}}. If a supersymmetric background is R-invariant then $F$ and $B$ must be valued in $( \wedge^2 E )^{{\mathrm{O}}(E)}$ while $C$ must be valued in $( \odot^2 E )^{{\mathrm{O}}(E)}$. But any element in $( \odot^2 E )^{{\mathrm{O}}(E)}$ must be a scalar multiple of the invariant inner product $\delta$, so we require $C^{ij} = c \delta^{ij}$, for some $c \in \Omega^0 (M)$. On the other hand, $( \wedge^2 E )^{{\mathrm{O}}(E)} =0$, for all $\eN \neq 2$, so we require $F=0$ and $B=0$. If $\eN=2$, any element in $\wedge^2 E$ is automatically ${{\mathrm{O}}(E)}$-invariant, so $F$ and $B$ are unconstrained. 

So let us now see what the Killing spinor equation \eqref{eq:KillingSpinorEquation} looks like for R-invariant supersymmetric backgrounds. If $\eN\neq 2$, up to a choice of R-symmetry gauge transformation, \eqref{eq:KillingSpinorEquation} reduces to 
\begin{equation}\label{eq:KillingSpinorEquationNNot2Rinvariant}
\nabla_\mu \epsilon^i = c \Gamma_\mu \epsilon^i~,
\end{equation}
for some $c \in \Omega^0 (M)$. This is essentially ($\eN$ copies of) a geometric Killing spinor equation. If $\eN=2$, \eqref{eq:KillingSpinorEquation} becomes\begin{equation}\label{eq:KillingSpinorEquationNIs2Rinvariant}
\nabla_\mu \epsilon^i + a_\mu \varepsilon^{ij} \epsilon^j = \varepsilon_{\mu}{}^{\nu\rho} b_\nu \varepsilon^{ij} \Gamma_\rho \epsilon^j + c \Gamma_\mu \epsilon^i~,
\end{equation}
for some abelian connection $a$, $b \in \Omega^1 (M)$ and $c \in \Omega^0 (M)$, where $\varepsilon^{ij} = - \varepsilon^{ji}$ and $\varepsilon^{12} =1$. Up to a redefinition of the R-symmetry gauge field $a \mapsto a - b$, equation \eqref{eq:KillingSpinorEquationNIs2Rinvariant} is precisely the Killing spinor equation for supersymmetric backgrounds of the so-called new minimal off-shell Poincaré supergravity theory in three dimensions (a.k.a. $(2,0)$ cosmological Poincaré supergravity). This can be verified by inspecting the supersymmetry variation of the gravitino field in this theory, which is conveniently summarised in equation (4.3) of \cite{Alkac:2014hwa}. 

\subsection{Trivial R-symmetry}
\label{sec:KillingSpinorTrivialRsymmetry}

If we have trivial R-symmetry, we can repeat the procedure above to obtain an alternative Killing spinor equation. The only difference is that we no longer have the R-symmetry gauge field $A$ and it is the action of $\beta$ in the Spencer cohomology group $H^{2,2} ( \fp_- , \fp )$ in \eqref{eq:22CohomologySolutionNoRsymmetry} that we would like to identify with the action of $\nabla$ on Killing spinors. 

If $\eN=1$, we get the same geometric Killing spinor equation as in \eqref{eq:KillingSpinorEquationNNot2Rinvariant}. If $\eN>2$, the Killing spinor equation we read off from \eqref{eq:22CohomologySolutionNoRsymmetry} trivialises further still, i.e. it says that all Killing spinors in this case are $\nabla$-parallel. The most interesting case is $\eN=2$, where the Killing spinor equation is 
\begin{equation}\label{eq:KillingSpinorEquationTrivialRsymmetry}
\nabla_\mu \epsilon^i =  - B_\mu \varepsilon^{ij} \epsilon^j + \varepsilon_{\mu}{}^{\nu\rho} B_\nu \varepsilon^{ij} \Gamma_\rho \epsilon^j + {\tilde C}^{ij} \Gamma_\mu \epsilon^j~,
\end{equation}
for some $B \in \Omega^1 (M)$ and ${\tilde C} \in \Omega^0 (M, \odot^2_0 E )$. Equation \eqref{eq:KillingSpinorEquationTrivialRsymmetry} is precisely the Killing spinor equation for supersymmetric backgrounds of the so-called old minimal off-shell Poincaré supergravity theory in three dimensions (a.k.a. $(1,1)$ cosmological Poincaré supergravity). This can be verified by inspecting the supersymmetry variation of the gravitino field in this theory in equation (3.3) of \cite{Alkac:2014hwa}.

\section{Maximally supersymmetric backgrounds}
\label{sec:MaximallySupersymmetricBackgrounds}

We will now derive the equations which characterise maximally supersymmetric backgrounds of the Killing spinor equation \eqref{eq:KillingSpinorEquation}. 

The first step is to compute the curvature $\mathscr{R}_{\mu\nu} := [ \mathscr{D}_\mu , \mathscr{D}_\nu ]$ of the superconnection $\mathscr{D}$ in \eqref{eq:KillingSpinorEquation}. Being valued in $\End {\hat S}$, $\mathscr{R}_{\mu\nu}$ admits a decomposition into components
\begin{equation}\label{eq:SupercurvatureDecomposition}
\mathscr{R}_{\mu\nu}^{ij} = \mathscr{U}_{\mu\nu}^{[ij]} \mathbb{1} + \mathscr{V}_{\mu\nu}^{(ij)} \mathbb{1}  + \mathscr{S}_{\mu\nu\rho}^{[ij]} \Gamma^\rho + \mathscr{T}_{\mu\nu\rho}^{(ij)} \Gamma^\rho~,
\end{equation}
and a short calculation reveals that
\begin{align}\label{eq:SupercurvatureComponentsUVST}
\mathscr{U}_{\mu\nu}^{[ij]} &= F_{\mu\nu}^{ij} + 2 B_{[\mu}^{ik} B_{\nu ]}^{jk}~, \nonumber \\
\mathscr{V}_{\mu\nu}^{(ij)} &= 4 \varepsilon_{\mu\nu}{}^\rho B_\rho^{k(i} C^{j)k} ~, \nonumber \\ 
\mathscr{S}_{\mu\nu\rho}^{[ij]} &= 2 \varepsilon_{\rho[\mu}{}^{\sigma} {\hat \nabla}_{\nu ]} B_\sigma^{ij} - 4 g_{\rho [\mu} B_{\nu ]}^{k[i} C^{j]k}~, \\
\mathscr{T}_{\mu\nu\rho}^{(ij)} &= \tfrac{1}{4} R_{\mu\nu\sigma\tau} \varepsilon_\rho{}^{\sigma\tau} \delta^{ij} + 2 g_{\rho[\mu} {\hat \nabla}_{\nu ]} C^{ij} + 2 \varepsilon_{\mu\nu\rho} C^{ik} C^{jk} -2 \varepsilon_{\mu\nu}{}^\sigma B_\sigma^{k(i} B_\rho^{j)k}~. \nonumber 
\end{align}

A few remarks are in order concerning the constituents of \eqref{eq:SupercurvatureComponentsUVST}. Firstly, we have defined the covariant derivatives:
\begin{equation}\label{eq:HatNablaBC}
{\hat \nabla}_\mu B_\nu^{ij} = \nabla_\mu B_\nu^{ij} + A_\mu^{ik} B_\nu^{kj} - B_\nu^{ik} A_\mu^{kj}~, \quad {\hat \nabla}_\mu C^{ij} = \nabla_\mu C^{ij} + A_\mu^{ik} C^{kj} - C^{ik} A_\mu^{kj}~,
\end{equation}
in the third and fourth lines of \eqref{eq:SupercurvatureComponentsUVST}. Since this defines the action of ${\hat \nabla} = \nabla + [A,-]$ on both $B$ and $C$, it guarantees that ${\hat \nabla}_\mu B_\nu \mapsto \lambda {\hat \nabla}_\mu B_\nu \lambda^{-1}$ and ${\hat \nabla}_\mu C \mapsto \lambda {\hat \nabla}_\mu C \lambda^{-1}$ under \eqref{eq:RSymmetryGaugeTransformations} and \eqref{eq:RSymmetryGaugeTransformationsBackground}. Secondly, we have used an identity; $- g_{\rho [\mu} \varepsilon_{\nu ]}{}^{\sigma\tau} B_\sigma^{ik} B_\tau^{jk} = \varepsilon_{\mu\nu}{}^\sigma B_{\sigma}^{k[i} B_{\rho}^{j]k}$ to simplify the terms in the third line of \eqref{eq:SupercurvatureComponentsUVST}. This identity follows using $\varepsilon_{\mu\nu\tau} \varepsilon^{\rho\sigma\tau} = -2 \delta_{[\mu}^\rho \delta_{\nu ]}^\sigma$. Finally, in the fourth line of \eqref{eq:SupercurvatureComponentsUVST}, $R_{\mu\nu\rho\sigma}$ denotes the components of the Riemann tensor of $g$. They arise from the identity 
\begin{equation}\label{eq:HatNablaCommutator}
[ {\hat \nabla}_\mu {\hat \nabla}_\nu ] \epsilon^i = \tfrac{1}{4} R_{\mu\nu\rho\sigma} \Gamma^{\rho\sigma} \epsilon^i + F_{\mu\nu}^{ij} \epsilon^j~,
\end{equation}
for any ${\hat \epsilon} \in {\hat \fS}(M)$. Since the Weyl tensor vanishes identically in three dimensions, we can write 
\begin{equation}\label{eq:RiemannRicci}
R_{\mu\nu\rho\sigma} = 2 g_{\rho [\mu} R_{\nu ]\sigma} - 2 g_{\sigma [\mu} R_{\nu ]\rho} - g_{\rho [\mu} g_{\nu ]\sigma} R~,
\end{equation}
in terms of the components $R_{\mu\nu}$ of the Ricci tensor and the scalar curvature $R$. 

The condition for a background to be maximally supersymmetric is precisely $\mathscr{R} =0$. For this to happen, each of the components in \eqref{eq:SupercurvatureComponentsUVST} must vanish identically. The form of the conditions one gets by setting to zero the third and fourth lines in \eqref{eq:SupercurvatureComponentsUVST} can be refined a bit by taking a Hodge dual on the $[\mu\nu ]$ indices. Doing so and using \eqref{eq:RiemannRicci} in the fourth line yields the following equations:
\begin{align}\label{eq:STHodgeDual} 
{\hat \nabla}_\mu B_\nu^{ij} - g_{\mu\nu} {\hat \nabla}^\rho B_\rho^{ij} &= -2 \varepsilon_{\mu\nu}{}^\rho B_\rho^{k[i} C^{j]k}~, \nonumber \\
\delta^{ij} ( R_{\mu\nu} - \half g_{\mu\nu} R ) &= -2 \varepsilon_{\mu\nu}{}^\rho {\hat \nabla}_\rho C^{ij} + 4 g_{\mu\nu} C^{ik} C^{jk} + 4 B_{(\mu}^{ik} B_{\nu )}^{jk}~.  
\end{align}
Contracting the first equation in \eqref{eq:STHodgeDual} with $g^{\mu\nu}$ implies ${\hat \nabla}^\rho B_\rho^{ij} =0$. Contracting the second equation in \eqref{eq:STHodgeDual} with $\varepsilon^{\mu\nu}{}_\sigma$ implies ${\hat \nabla}_\sigma C^{ij}  =0$. The second equation in \eqref{eq:STHodgeDual} is now symmetric in $(\mu\nu )$ and $(ij)$, and contracting it with $g^{\mu\nu} \delta^{ij}$ fixes the scalar curvature:
\begin{equation}\label{eq:ScalarCurvature}
R = -\tfrac{8}{\eN} ( 3 C^{ij} C^{ij} + B_\mu^{ij} B^{\mu\, ij} )~.
\end{equation}
Now contracting the second equation in \eqref{eq:STHodgeDual} with only $\delta^{ij}$, and substituting \eqref{eq:ScalarCurvature}, we fix the Ricci tensor: 
\begin{equation}\label{eq:RicciTensor}
R_{\mu\nu} = \tfrac{4}{\eN} ( B_\mu^{ij} B_\nu^{ij} - g_{\mu\nu} ( 2 C^{ij} C^{ij} + B_\rho^{ij} B^{\rho\, ij} ) )~.
\end{equation}
Finally, substituting \eqref{eq:RicciTensor} (and its trace \eqref{eq:ScalarCurvature}) back into the second equation in \eqref{eq:STHodgeDual} yields  
\begin{equation}\label{eq:RicciTensorRTracelessPart}
B_{(\mu}^{ik} B_{\nu )}^{jk} - \tfrac{1}{\eN} \delta^{ij} B_{\mu}^{kl} B_{\nu}^{kl} = - g_{\mu\nu} ( C^{ik} C^{jk} - \tfrac{1}{\eN} \delta^{ij} C^{kl} C^{kl} )~.
\end{equation}

In summary, we have proved that $\mathscr{R} =0$ if and only if all of the following conditions are satisfied:
\begin{align}\label{eq:NextendedMaximalSupersymmetryConditions} 
& F_{\mu\nu} = [ B_\mu , B_\nu ]~, \quad [ B_\mu , C ] = 0~, \quad {\hat \nabla}_\mu B_\nu = 2 \varepsilon_{\mu\nu}{}^\rho B_\rho C~, \quad {\hat \nabla}_\mu C =0~, \nonumber \\
& B_{(\mu} B_{\nu )} - \tfrac{1}{\eN} \tr ( B_{\mu} B_{\nu} ) \mathbb{1} = g_{\mu\nu} ( C^2 - \tfrac{1}{\eN} \tr ( C^2 ) \mathbb{1} )~, \\
& R_{\mu\nu} = -\tfrac{4}{\eN} \tr ( B_\mu B_\nu + g_{\mu\nu} ( 2 C^2 - B_\rho B^\rho ) )~,  \nonumber
\end{align}
where $F_{\mu\nu}$, $B_\mu$ and $C$ are to be thought of in \eqref{eq:NextendedMaximalSupersymmetryConditions} as being matrix-valued in $\Mat_{\eN} ( \RR )$ (we have used $\mathbb{1}$ to denote the $\eN\times \eN$ identity matrix here and $\tr$ denotes the matrix trace).

It will be useful in our forthcoming analysis to understand when a
maximally supersymmetric background solving
\eqref{eq:NextendedMaximalSupersymmetryConditions} is (locally)
conformally flat. Recall that in three dimensions this is
characterised by a vanishing Cotton-York tensor. The components of the
Cotton-York tensor in three dimensions are
\begin{equation}\label{eq:CottonYork}
C_{\mu\nu\rho} = - 2 \nabla_{[\mu} R_{\nu ]\rho} - \half g_{\rho [\mu} \nabla_{\nu ]} R~.
\end{equation}
(Our conventions differ by a sign from the usual.)  This can be
computed for any maximally supersymmetric background, using
\eqref{eq:NextendedMaximalSupersymmetryConditions}, which tells us
that
\begin{equation}\label{eq:CottonYorkMaximalSupersymmetry}
C_{\mu\nu\rho} = \tfrac{24}{\eN} \varepsilon_{\mu\nu}{}^\sigma \tr ( C ( B_\sigma B_\rho - \tfrac{1}{3} g_{\sigma\rho} B_\tau B^\tau ) )  = \tfrac{24}{\eN^2}  \varepsilon_{\mu\nu}{}^\sigma \tr ( B_\sigma B_\rho - \tfrac{1}{3} g_{\sigma\rho} B_\tau B^\tau ) \tr C~.
\end{equation}
The second equality in \eqref{eq:CottonYorkMaximalSupersymmetry} follows by matrix multiplying the second line of \eqref{eq:NextendedMaximalSupersymmetryConditions} with $C$ and taking the trace. Notice that $\tr C$ is a constant, as a consequence of ${\hat \nabla}_\mu C =0$ in the first line of \eqref{eq:NextendedMaximalSupersymmetryConditions}.

So we have learned that any maximally supersymmetric background can be locally conformally flat under only two circumstances; either $\tr C =0$, or $\tr C \neq 0$ and $\tr ( B_\mu B_\nu ) =  \tfrac{1}{3} g_{\mu\nu} \tr ( B_\rho B^\rho )$. In the latter case, one finds using  \eqref{eq:NextendedMaximalSupersymmetryConditions} that $R_{\mu\nu} = \tfrac{1}{3} g_{\mu\nu} R$ with $R$ constant, whence $M$ must be locally isometric to a space form (i.e. $\AdS_3$ if $R<0$, $\RR^{1,2}$ if $R=0$ or ${\mathrm{dS}}_3$ if $R>0$).

It is beyond the scope of this paper to attempt to solve \eqref{eq:NextendedMaximalSupersymmetryConditions} for arbitrary $\eN$. So we shall focus on the more tractable cases of $\eN=1$ and $\eN=2$ (with and without R-symmetry).

\subsection{\texorpdfstring{$\eN=1$}{N=1}}
\label{sec:Nequals1}

Here the conditions \eqref{eq:NextendedMaximalSupersymmetryConditions} simplify a great deal. The R-symmetry is necessarily trivial so $A$ and $B$ are both zero, while $C$ must be constant and $R_{\mu\nu} = -8 C^2 g_{\mu\nu}$. So, up to local isometry, the only maximally supersymmetric backgrounds are either $\AdS_3$ (if $C \neq 0$) or $\RR^{1,2}$ (if $C=0$).

\subsection{\texorpdfstring{$\eN=2$}{N=2} without R-symmetry}
\label{sec:Nequals2WithoutRsymmetry}

Here the conditions \eqref{eq:NextendedMaximalSupersymmetryConditions} are simplified by comparing the data with the relevant Killing spinor equation \eqref{eq:KillingSpinorEquationTrivialRsymmetry}. This says that we must fix $A=B$ and $C = {\tilde C}$. Since $\tr C =0$, we know already that all the maximally supersymmetric backgrounds in this case must be locally conformally flat.

Since $\eN=2$, we can write $B_\mu^{ij} = B_\mu \varepsilon^{ij}$, where $\varepsilon^{ij} = - \varepsilon^{ji}$ and $\varepsilon^{12} =1$. The conditions in \eqref{eq:NextendedMaximalSupersymmetryConditions} reduce to
\begin{align}\label{eq:2extendedMaximalSupersymmetryConditionsWithoutRsymmetry} 
B_\mu {\tilde C}^{ij} &= 0~, \quad \nabla_\mu B_\nu = 0~, \quad \nabla_\mu {\tilde C}^{ij} = 2 B_\mu \varepsilon^{k(i} {\tilde C}^{j)k}~, \nonumber \\
R_{\mu\nu} &= 4  ( B_\mu B_\nu - g_{\mu\nu} ( {\tilde C}^{ij} {\tilde C}^{ij} + B_\rho B^\rho ) )~.  
\end{align}
Notice that the third equation in the first line of \eqref{eq:2extendedMaximalSupersymmetryConditionsWithoutRsymmetry} implies ${\tilde C}^{ij} {\tilde C}^{ij}$ is a (non-negative) constant. 

If ${\tilde C}^{ij} {\tilde C}^{ij} > 0$, contracting ${\tilde C}^{ij}$ with the first equation in the first line of \eqref{eq:2extendedMaximalSupersymmetryConditionsWithoutRsymmetry} implies $B =0$. In that case, \eqref{eq:2extendedMaximalSupersymmetryConditionsWithoutRsymmetry} implies ${\tilde C}$ is constant and $R_{\mu\nu} = - 4 {\tilde C}^{ij} {\tilde C}^{ij}  g_{\mu\nu}$. Thus, up to local isometry, the only maximally supersymmetric background here is $\AdS_3$. 

If ${\tilde C}^{ij} {\tilde C}^{ij} = 0$ then ${\tilde C} =0$ and \eqref{eq:2extendedMaximalSupersymmetryConditionsWithoutRsymmetry} reduces to
\begin{equation}\label{eq:2extendedMaximalSupersymmetryConditionsWithoutRsymmetryCzero}
\nabla_\mu B_\nu = 0~, \quad R_{\mu\nu} = 4  ( B_\mu B_\nu - g_{\mu\nu} B_\rho B^\rho )~.
\end{equation}
From \eqref{eq:2extendedMaximalSupersymmetryConditionsWithoutRsymmetryCzero}, we deduce that $| B |^2 := g^{\mu\nu} B_\mu B_\nu$ is constant and $M$ must be locally isometric to a symmetric space. If $B=0$ then obviously $M$ is locally isometric to $\RR^{1,2}$. If $B\neq 0$, we have three options: 

$\bullet$ If $| B |^2 <0$, $M$ is locally isometric to $\RR \times S^2$.

$\bullet$ If $| B |^2 =0$, $M$ is locally isometric to a Cahen-Wallach space $\mathrm{CW}_3$.

$\bullet$ If $| B |^2 >0$, $M$ is locally isometric to $\AdS_2 \times \RR$.
 
\subsection{\texorpdfstring{$\eN=2$}{N=2} with R-symmetry}
\label{sec:Nequals2WithRsymmetry}
 
Since $\eN=2$, we can write $A_\mu^{ij} = A_\mu \varepsilon^{ij}$ and $B_\mu^{ij} = B_\mu \varepsilon^{ij}$ as above. But now $A$ and $B$ don't have to be equal to each other and $C$ doesn't have to be traceless. Let us write $C^{ij} = {\tilde C}^{ij} + c \delta^{ij}$, where ${\tilde C} \in \Omega^0 (M, \odot^2_0 E )$ and $c \in \Omega^0 (M)$.

The conditions in \eqref{eq:NextendedMaximalSupersymmetryConditions} reduce to
\begin{align}\label{eq:2extendedMaximalSupersymmetryConditionsWithRsymmetry} 
F_{\mu\nu} &= 0~, \quad B_\mu {\tilde C}^{ij} = 0~, \quad c {\tilde C}^{ij} = 0~, \nonumber \\
\nabla_\mu B_\nu &= 2c \varepsilon_{\mu\nu}{}^\rho B_\rho~, \quad \nabla_\mu c = 0~, \quad {\hat \nabla}_\mu {\tilde C}^{ij} = 0~, \\
R_{\mu\nu} &= 4  ( B_\mu B_\nu - g_{\mu\nu} ( {\tilde C}^{ij} {\tilde C}^{ij} + 2 c^2 + B_\rho B^\rho ) )~. \nonumber  
\end{align}
The first condition in \eqref{eq:2extendedMaximalSupersymmetryConditionsWithRsymmetry} tells us that $A$ must be a flat connection. At least locally, this means $A_\mu = \partial_\mu \phi$, for some $\phi \in \Omega^0 (M)$. By defining $\lambda = \exp ( \phi \varepsilon ) \in \Omega^0 (M, \SO(2) )$ as our gauged R-symmetry transformation, under \eqref{eq:RSymmetryGaugeTransformations} and \eqref{eq:RSymmetryGaugeTransformationsBackground} we see that $A_\mu \mapsto 0$ and ${\tilde C} \mapsto \lambda {\tilde C} \lambda^{-1} =: {\tilde C}^\prime$ (with all the other background data left unchanged). So let us make this convenient choice of gauge, and thereby fix $A=0$ and replace ${\tilde C}$ with ${\tilde C}^\prime$ in \eqref{eq:2extendedMaximalSupersymmetryConditionsWithRsymmetry}.

The second line of \eqref{eq:2extendedMaximalSupersymmetryConditionsWithRsymmetry} now tells us that both $c$ and ${\tilde C}^\prime$ must be constant. Furthermore, the third condition in the first line of \eqref{eq:2extendedMaximalSupersymmetryConditionsWithRsymmetry} says that either $c$ or ${\tilde C}^\prime$ (or both) must be zero.

If ${\tilde C}^\prime \neq 0$, \eqref{eq:2extendedMaximalSupersymmetryConditionsWithRsymmetry} implies $B=0$, $c=0$ and $R_{\mu\nu} = - 4 {\tilde C}^{\prime\, ij} {\tilde C}^{\prime\, ij} g_{\mu\nu}$. Thus, up to local isometry, the only maximally supersymmetric background here is $\AdS_3$.

If ${\tilde C}^\prime = 0$ then \eqref{eq:2extendedMaximalSupersymmetryConditionsWithRsymmetry} reduces to
\begin{equation}\label{eq:2extendedMaximalSupersymmetryConditionsWithRsymmetryCzero}
\nabla_\mu B_\nu = 2c \varepsilon_{\mu\nu}{}^\rho B_\rho~, \quad R_{\mu\nu} = 4  ( B_\mu B_\nu - g_{\mu\nu} ( 2 c^2 + B_\rho B^\rho ) )~.
\end{equation}
Notice that any maximally supersymmetric background obeying \eqref{eq:2extendedMaximalSupersymmetryConditionsWithRsymmetryCzero} is guaranteed to be R-invariant (since ${\tilde C}^\prime$ was the only remaining piece of background data which transformed non-trivially under R-symmetry).

If ${\tilde C}^\prime = 0$ and $c=0$, \eqref{eq:2extendedMaximalSupersymmetryConditionsWithRsymmetryCzero} is identical to \eqref{eq:2extendedMaximalSupersymmetryConditionsWithoutRsymmetryCzero} and we recover exactly the same conformally flat maximally supersymmetric backgrounds as in the case of $\eN=2$ without R-symmetry, i.e. $\RR^{1,2}$ if $B=0$, or, if $B\neq 0$, either $\RR \times S^2$ if $|B|^2 <0$, $\mathrm{CW}_3$ if $|B|^2 =0$, or $\AdS_2 \times \RR$ if $|B|^2 >0$. 

If ${\tilde C}^\prime = 0$, $c\neq 0$ and $B=0$, \eqref{eq:2extendedMaximalSupersymmetryConditionsWithRsymmetryCzero} reduce to $R_{\mu\nu} = - 8 c^2 g_{\mu\nu}$. So again, up to local isometry, the only maximally supersymmetric background here is $\AdS_3$.

\subsubsection{Backgrounds which are not locally conformally flat}
\label{sec:NonConformallyFlatBackgrounds}

If ${\tilde C}^\prime = 0$, $c\neq 0$ and $B\neq 0$, using \eqref{eq:CottonYorkMaximalSupersymmetry}, we see that the components of Cotton-York tensor are 
\begin{equation}\label{eq:CottonYorkMaximalSupersymmetryNEquals2}
C_{\mu\nu\rho} = -24 c  \varepsilon_{\mu\nu}{}^\sigma ( B_\sigma B_\rho - \tfrac{1}{3} g_{\sigma\rho} |B|^2 )~.
\end{equation}
Since $c\neq 0$, the only way \eqref{eq:CottonYorkMaximalSupersymmetryNEquals2} could vanish identically would be if $B_\mu B_\nu = \tfrac{1}{3} g_{\mu\nu} |B|^2$. But contracting this condition with $B^\nu$ implies $B_\mu |B|^2 =0$ and, since $B \neq 0$, this implies $|B|^2 = 0$ and thus $B_\mu B_\nu =0$ in the original condition. Whence, a contradiction. We therefore see that any maximally supersymmetric background solving \eqref{eq:2extendedMaximalSupersymmetryConditionsWithRsymmetryCzero} in this case will not be locally conformally flat.

The precise value of $c\neq 0$ is unimportant and it is convenient to fix it by redefining
\begin{equation}\label{eq:Weylc}
g_{\mu\nu} \mapsto \tfrac{1}{16c^2} g_{\mu\nu}~, \quad B_\mu \mapsto \half B_\mu~.
\end{equation}
The equations of interest \eqref{eq:2extendedMaximalSupersymmetryConditionsWithRsymmetryCzero} (without indices) then become
\begin{equation}\label{eq:2extendedMaximalSupersymmetryConditionsWithRsymmetryCzeroRescaled}
\nabla B = \tfrac{\sigma}{2} {\star_g B}~, \quad {\mathrm{Ric}}_g =  B \otimes B - ( |B|^2 + \half ) g~,
\end{equation}
where we have used $\sigma$ to denote the sign of $c$, $\star_g$ denotes the Hodge dual with respect to $g$ and $\mathrm{Ric}_g$ denotes the Ricci tensor of $g$. Notice that the first equation in \eqref{eq:2extendedMaximalSupersymmetryConditionsWithRsymmetryCzeroRescaled} implies that $B$ defines a Killing vector $B^\sharp$ with constant norm $|B|^2$.

If $|B|^2 \neq 0$, let 
\begin{equation}\label{eq:BSquaredNonZeroLineBundle}
\varpi := |B|^{-2} B~, \quad h := g - |B|^{-2} B \otimes B~.
\end{equation}
It follows that $h$ is nondegenerate and defines a metric on a surface $\Sigma$ in $M$. Indeed, writing
\begin{equation}\label{eq:BSquaredNonZeroMetric}
g = |B|^{2} \varpi \otimes \varpi + h~,
\end{equation}
defines $M$ metrically as a line bundle over $\Sigma$. The signature of $h$ is determined by the sign $\tau$ of $|B|^2$. If $\tau = +1$ (i.e. a spacelike line bundle) then $h$ is lorentzian. If $\tau =-1$ (i.e. a timelike line bundle) then $h$ is riemannian.

In terms of \eqref{eq:BSquaredNonZeroLineBundle}, the equations in \eqref{eq:2extendedMaximalSupersymmetryConditionsWithRsymmetryCzeroRescaled} imply
\begin{equation}\label{eq:BSquaredNonZeroMaximalSupersymmetryConditions}
\rd \varpi = \sigma \tau ( \tau |B|^2 )^{-\half} \mathrm{vol}_h~, \quad \mathrm{Ric}_h =  - ( |B|^2 + 1 ) h~,
\end{equation}
where $\mathrm{vol}_h := {\star_h 1}$ is the volume form on $\Sigma$. The second condition in \eqref{eq:BSquaredNonZeroMaximalSupersymmetryConditions} says that $\Sigma$ must be locally isometric to a space form with constant scalar curvature $R_h = - 2( |B|^2 + 1 )$. We therefore have three distinct cases to consider, according to whether this scalar curvature is positive, zero or negative:

If $R_h >0$ then $|B|^2 + 1 <0$, so $|B|^2 <0$ and $\tau =-1$. Let $h_{S^2}$ denote the unit-radius metric on $S^2$ and let $\varpi_{S^2}$ denote the canonical one-form obeying $\rd \varpi_{S^2} = \mathrm{vol}_{h_{S^2}}$. In terms of this data, we can identify
\begin{equation}\label{eq:BSquaredPlusOneNegativeData}
\varpi |_\Sigma = \tfrac{\sigma ( - |B|^2 )^{-\tfrac12}}{|B|^2 + 1} \varpi_{S^2}~, \quad h = - \tfrac{1}{|B|^2 + 1} h_{S^2}~,
\end{equation}
in \eqref{eq:BSquaredNonZeroMaximalSupersymmetryConditions}. If we choose local coordinates $(x,y,z)$ on $M$ such that $B^\sharp$ is aligned with $\partial_z$ then we can take $h_{S^2} = \rd x^2 + \cos^2 x \, \rd y^2$ and $\varpi_{S^2} = \sin x \, \rd y$. Fixing the constant of proportionality such that $B^\sharp = \sigma ( - |B|^2 )^{\half} (|B|^2 + 1)\, \partial_z$ then allows us to write
\begin{equation}\label{eq:BSquaredPlusOneNegativeMetric}
g = \alpha^2 \left( -\alpha^2 ( \rd z +  \sin x \, \rd y )^2 + \rd x^2 + \cos^2 x \, \rd y^2 \right)~,
\end{equation}
where $\alpha^2 := - ( |B|^2 +1)^{-1}$. In this case, $M$ can be thought of as a timelike line bundle over $S^2$. We will prove in Appendix~\ref{sec:SU2} that \eqref{eq:BSquaredPlusOneNegativeMetric} also corresponds to a left-invariant lorentzian metric on the Lie group $SU(2)$.

If $R_h =0$ then $|B|^2 = -1$, so $\tau =-1$. In terms of the flat euclidean metric $h_{\RR^2}$ on $\RR^2$ and the canonical one-form $\varpi_{\RR^2}$ obeying $\rd \varpi_{\RR^2} = \mathrm{vol}_{h_{\RR^2}}$, we can identify
\begin{equation}\label{eq:BSquaredPlusOneZeroData}
\varpi |_\Sigma = - \sigma \varpi_{\RR^2}~, \quad h = h_{\RR^2}~,
\end{equation}
in \eqref{eq:BSquaredNonZeroMaximalSupersymmetryConditions}. If we choose local coordinates $(x,y,z)$ on $M$ such that $B^\sharp$ is aligned with $\partial_z$ then we can take $h_{\RR^2} = \rd x^2 + \rd y^2$ and $\varpi_{\RR^2} = x  \rd y$. Fixing $B^\sharp = - \sigma \partial_z$ then allows us to write
\begin{equation}\label{eq:BSquaredPlusOneZeroMetric}
g = - ( \rd z +  x \rd y )^2 + \rd x^2 + \rd y^2~.
\end{equation}
In this case, $M$ can be thought of as a timelike line bundle over $\RR^2$. We will prove in Appendix~\ref{sec:Heis3} that \eqref{eq:BSquaredPlusOneZeroMetric} also corresponds to a left-invariant lorentzian metric on the three-dimensional Heisenberg Lie group $Heis_3$.

If $R_h <0$ then $|B|^2 + 1 >0$, so $\tau =-1$ if $-1 < |B|^2 < 0$ or $\tau =+1$ if $|B|^2 >0$. Let $h_-$ denote a metric on a two-dimensional space form with constant negative curvature $R_{h_-} =-2$. If $\tau =-1$, $h_- = h_{H^2}$ is the unit-radius metric on $H^2$. If $\tau =+1$, $h_- = h_{\AdS_2}$ is the unit-radius metric on $\AdS_2$. In either case, let $\varpi_-$ denote the canonical one-form obeying $\rd \varpi_- = \mathrm{vol}_{h_-}$. In terms of this data, we can identify
\begin{equation}\label{eq:BSquaredPlusOnePositiveData}
\varpi |_\Sigma = \tfrac{\sigma \tau ( \tau |B|^2 )^{-\half}}{|B|^2 + 1} \varpi_{-}~, \quad h = \tfrac{1}{|B|^2 + 1} h_{-}~,
\end{equation}
in \eqref{eq:BSquaredNonZeroMaximalSupersymmetryConditions}. If we choose local coordinates $(x,y,z)$ on $M$ such that $B^\sharp$ is aligned with $\partial_z$ then we can take $h_- = \rd x^2 - \tau \mathrm{e}^{2x} \rd y^2$ and $\varpi_- = \mathrm{e}^{x} \rd y$. Fixing $B^\sharp = \sigma \tau ( \tau |B|^2 )^{\half} (|B|^2 + 1)\, \partial_z$ then allows us to write
\begin{equation}\label{eq:BSquaredPlusOnePositiveMetric}
g = \beta^2 \left( \tau \beta^2 ( \rd z + \mathrm{e}^{x} \rd y )^2 +\rd x^2 - \tau \mathrm{e}^{2x} \rd y^2 \right)~,
\end{equation}
where $\beta^2 := ( |B|^2 +1)^{-1}$. In this case, $M$ can be thought
of as a timelike line bundle over $H^2$ for $-1 < |B|^2 < 0$ (when
$\tau =-1$) or a spacelike line bundle over $\AdS_2$ for $|B|^2 >0$
(when $\tau =+1$). We will prove in Appendix~\ref{sec:RAff1} that
\eqref{eq:BSquaredPlusOnePositiveMetric} also corresponds to a
left-invariant lorentzian metric on the Lie group
$\RR^+ {\times} \Aff^+(1)$, where $\Aff^+(1)$ denotes the identity
component of the two-dimensional affine Lie group.

The only remaining case to consider is when $|B|^2 =0$. As we will prove in Appendix~\ref{sec:BSquaredZero}, here one can always choose local coordinates $(u,v,x)$ on $M$ such that $B^\sharp$ is aligned with $\partial_v$ and 
\begin{equation}\label{eq:BSquaredZeroMetric}
g = 2 \mathrm{e}^{x} \rd u \rd v - \mathrm{e}^{2x} \rd u^2 + \rd x^2~.
\end{equation}
The metric \eqref{eq:BSquaredZeroMetric} is locally conformally equivalent to a pp-wave. We will prove in Appendix~\ref{sec:RAff1} that it also corresponds to a left-invariant lorentzian metric on $\RR^+ {\times} \Aff^+(1)$.

In summary, we have found that any maximally supersymmetric background which is not locally conformally flat must be locally isometric to a three-dimensional lorentzian Lie group $G$ equipped with a particular left-invariant metric. More precisely,  

$\bullet$ If $| B |^2 < -1$, $G = SU(2)$ with left-invariant metric \eqref{eq:BSquaredPlusOneNegativeMetric}.

$\bullet$ If $| B |^2 = -1$, $G = Heis_3$ with left-invariant metric \eqref{eq:BSquaredPlusOneZeroMetric}.

$\bullet$ If $| B |^2 > -1$, $G = \RR^+ {\times} \Aff^+(1)$ with left-invariant metric \eqref{eq:BSquaredPlusOnePositiveMetric} if $|B|^2 \neq 0$ or \eqref{eq:BSquaredZeroMetric} if $|B|^2 =0$.

It is worth emphasising that most of the backgrounds we have classified in this section are already known in the literature. For example, section 5 in \cite{Knodel:2015byb} obtains almost all of them, except in the $|B|^2 =0$ case which we have finally supplemented.


In a previous work \cite{deMedeiros:2016srz}, following a similar strategy based on Spencer cohomology, we were able to classify (up to local isometry) all maximally supersymmetric backgrounds for a Killing spinor equation that we identified with the old minimal off-shell formulation of Poincaré supergravity in four dimensions. Three of those backgrounds are locally isometric to the Lie groups $\RR \times S^3$, $NW_4$ (the Nappi-Witten group) and $\AdS_3 \times \RR$, equipped with their respective bi-invariant lorentzian metrics. It is curious to note that the Lie algebra of $\RR \times S^3$ is isomorphic to the isometry algebra of \eqref{eq:BSquaredPlusOneNegativeMetric}, the Lie algebra of $NW_4$ is isomorphic to the isometry algebra of \eqref{eq:BSquaredPlusOneZeroMetric}, and the Lie algebra of $\AdS_3 \times \RR$ is isomorphic to the isometry algebras of both \eqref{eq:BSquaredPlusOnePositiveMetric} and \eqref{eq:BSquaredZeroMetric}. It is amusing to speculate whether this fact could be more than a mere coincidence.

\section{Killing superalgebras}
\label{sec:KillingSuperalgebras}

We would like to define a Killing superalgebra ${\hat \fk}$ to be a Lie superalgebra whose odd part is
\begin{equation}\label{eq:KSAOdd}
{\hat \fk}_{\bar 1} = \{ {\hat \epsilon} \in {\hat \fS}(M) \, | \, \eD_X {\hat \epsilon} =0, \forall \, X \in \fX(M) \}~,
\end{equation}
where, in components,
\begin{equation}\label{eq:Superconnection}
\eD_\mu \epsilon^i := {\hat \nabla}_\mu \epsilon^i  - \beta_\mu^{ij} \epsilon^j = {\hat \nabla}_\mu \epsilon^i - \Lambda_\mu^{ij} \epsilon^j -  \varepsilon_{\mu}{}^{\nu\rho} B_\nu^{ij} \Gamma_\rho \epsilon^j - C^{ij} \Gamma_\mu \epsilon^j~,
\end{equation}
so $\beta$ is precisely of the form \eqref{eq:22CocycleCondition1Solution}, with $\Lambda , B \in \Omega^1 (M, \wedge^2 E )$ and $C \in \Omega^0 (M, \odot^2 E )$. We could, of course, remove $\Lambda$ in \eqref{eq:Superconnection} by redefining $A \mapsto A + \Lambda$ to recover the form of the Killing spinor equation in \eqref{eq:KillingSpinorEquation}. But it will be convenient to keep $\Lambda$ unconstrained for the time being.

The even part ${\hat \fk}_{\bar 0}$ of ${\hat \fk}$ must contain elements which act as endomorphisms of ${\hat \fk}_{\bar 1}$, in order to assign a bracket $[{\hat \fk}_{\bar 0},{\hat \fk}_{\bar 1}] \subset {\hat \fk}_{\bar 1}$. If $\eL_X$ denotes the Lie derivative along $X \in \fX(M)$, let us write
\begin{equation}\label{eq:KillingVectors}
\fK(M) = \{ X \in \fX(M) \, |\, \eL_X g = 0 \}~,
\end{equation}
as the subspace of Killing vectors on $M$. For any $X \in \fK(M)$ and ${\hat \epsilon} \in {\hat \fS}(M)$, we use the connection ${\hat \nabla}$ in \eqref{eq:HatNablaComponents} to define
\begin{equation}\label{eq:GaugedSpinorialLieDerivative}
{\hat \eL}_X {\hat \epsilon} =  {\hat \nabla}_X {\hat \epsilon}  + \tfrac{1}{4} \rd X^\flat {\hat \epsilon}~,
\end{equation}
as the \lq gauged' spinorial Lie derivative of ${\hat \epsilon}$ along $X$. As opposed to its more familiar ungauged counterpart $\eL_X$ with respect to $\nabla$, ${\hat \eL}_X$ in \eqref{eq:GaugedSpinorialLieDerivative} has the advantage of transforming covariantly under gauged R-symmetry transformations (i.e. ${\hat \eL}_X {\hat \epsilon} \mapsto \lambda {\hat \eL}_X {\hat \epsilon}$ under \eqref{eq:RSymmetryGaugeTransformations}), and is therefore an endomorphism of ${\hat \fS}(M)$. 

For any $X \in \fK(M)$, $Y \in \fX(M)$ and $\Upsilon \in \Omega^\bullet(M,\End E)$, as endomorphisms of ${\hat \fS}(M)$, we have the identities
\begin{equation}\label{eq:LNablaGamma}
[ {\hat \eL}_X , {\hat \nabla}_Y ] = {\hat \nabla}_{[X,Y]} + F(X,Y)~, \quad [ {\hat \eL}_X , \Upsilon ] = {\hat \eL}_X \Upsilon := \eL_X \Upsilon + [ A_X , \Upsilon ]~.
\end{equation}
It follows that the superconnection $\eD$ in \eqref{eq:Superconnection} obeys
\begin{equation}\label{eq:LD}
[ {\hat \eL}_X , \eD_Y ] = \eD_{[X,Y]} - \iota_Y ( {\hat \eL}_X \beta - \iota_X F )~,
\end{equation}
for all $X \in \fK(M)$, $Y \in \fX(M)$. So we see that ${\hat \eL}_X$ is not guaranteed to be an endomorphism of ${\hat \fk}_{\bar 1}$ unless ${\hat \eL}_X \beta - \iota_X F$ annihilates  ${\hat \fk}_{\bar 1}$. 

We could, for example, restrict in ${\hat \fk}_{\bar 0}$ to only those $X \in \fK(M)$ which \lq preserve the background data', in the sense that 
\begin{equation}\label{eq:BackgroundPreservingKV}
{\hat \eL}_X \beta = 0~, \quad \iota_X F = 0~.
\end{equation}
Notice that taking $\rd^{\hat \nabla}$ of the second condition in \eqref{eq:BackgroundPreservingKV} and using the Bianchi identity $\rd^{\hat \nabla} F =0$ implies ${\hat \eL}_X F = ( \rd^{\hat \nabla} \iota_X + \iota_X \rd^{\hat \nabla} ) F = 0$. 

However, the conditions in \eqref{eq:BackgroundPreservingKV} will turn out to be a bit too restrictive for our purposes. We shall instead restrict in ${\hat \fk}_{\bar 0}$ to only those $X \in \fK(M)$ which \lq preserve the background data up to R-symmetry', in the sense that 
\begin{equation}\label{eq:BackgroundPreservingKVModR}
{\hat \eL}_X \beta = - [ \theta_X , \beta ]~, \quad \iota_X F =  \rd^{\hat \nabla} \theta_X~,
\end{equation}
for some $\theta_X \in \Omega^0(M,\fso(E))$. Taking $\rd^{\hat \nabla}$ of the second condition in \eqref{eq:BackgroundPreservingKVModR} now implies ${\hat \eL}_X F = ( \rd^{\hat \nabla} )^2 \theta_X = - [ \theta_X ,F]$. Moreover, using \eqref{eq:LD}, we see that   
\begin{equation}\label{eq:LPlusThetaD}
[ {\hat \eL}_X + \theta_X , \eD_Y ] = \eD_{[X,Y]} - \iota_Y ( {\hat \eL}_X \beta + [ \theta_X , \beta ] - \iota_X F + \rd^{\hat \nabla} \theta_X ) = \eD_{[X,Y]}~,
\end{equation}
with the final equality following as a direct consequence of \eqref{eq:BackgroundPreservingKVModR}. Whence, any $X \in \fK(M)$ obeying \eqref{eq:BackgroundPreservingKVModR} defines an endomorphism ${\hat \eL}_X + \theta_X$ of ${\hat \fk}_{\bar 1}$.

Notice, however, that the assignment of $\theta_X \in \Omega^0(M,\fso(E))$ to $X \in \fK(M)$ is not unique. Any $\rho \in \Omega^0(M,\fso(E))$ obeying 
\begin{equation}\label{eq:BackgroundPreservingR}
[ \rho , \beta ] =0~, \quad {\hat \nabla} \rho =0~,
\end{equation}
can be added to $\theta_X$ and still solves \eqref{eq:BackgroundPreservingKVModR}. If we define the space of all such elements as
\begin{equation}\label{eq:R}
\fR = \{ \rho \in \Omega^0(M,\fso(E)) \, | \, [ \rho , \beta ] =0 , \,  {\hat \nabla} \rho =0 \}~,
\end{equation}
then the assignment we are after corresponds to an element $\theta \in \Hom( \fK(M) , \Omega^0(M,\fso(E)) / \fR )$. So $\theta$ itself can also be thought of as being part of the background data for the Killing superalgebra. But since we want to \lq preserve the background data up to R-symmetry', we should also insist that
\begin{equation}\label{eq:BackgroundPreservingKVModRTheta}
{\hat \eL}_X \theta = - [ \theta_X , \theta ]~,
\end{equation}
for all $X \in \fK(M)$ solving \eqref{eq:BackgroundPreservingKVModR} or, equivalently, that 
\begin{equation}\label{eq:BackgroundPreservingKVModRTheta2}
{\hat \nabla}_X \theta_Y = - [ \theta_X , \theta_Y ] + \theta_{[X,Y]}~,
\end{equation}
for all $X,Y \in \fK(M)$ solving \eqref{eq:BackgroundPreservingKVModR}.

Now let us define the even part of the Killing superalgebra ${\hat \fk}$ to be
\begin{equation}\label{eq:KSAEven}
{\hat \fk}_{\bar 0} = {\hat \fk}_{\bar 0}^{(KV)}  \oplus {\hat \fk}_{\bar 0}^{(R)}~,
\end{equation}
where
\begin{equation}\label{eq:KSAEvenKV}
{\hat \fk}_{\bar 0}^{(KV)} = \{ X \in \fK(M) \, | \, {\hat \eL}_X \beta = - [ \theta_X , \beta ] , \, \iota_X F =  \rd^{\hat \nabla} \theta_X , \, {\hat \eL}_X \theta = - [ \theta_X , \theta ] \}~,
\end{equation}
and
\begin{equation}\label{eq:KSAEvenR}
{\hat \fk}_{\bar 0}^{(R)} = \{ \rho \in \Omega^0(M,\fso(E)) \, | \, [ \rho , \beta ] =0 , \,  {\hat \nabla} \rho =0 , \, [ \rho , \theta ] =0 \}~.
\end{equation}
Notice that the conditions in \eqref{eq:KSAEvenKV} are well-defined under $\theta \mapsto \theta + \rho$, for any $\rho \in {\hat \fk}_{\bar 0}^{(R)}$. In terms of the specific background data for $\beta$ in \eqref{eq:Superconnection}, it is easily verified that the condition ${\hat \eL}_X \beta = - [ \theta_X , \beta ]$ in \eqref{eq:KSAEvenKV} is equivalent to
\begin{equation}\label{eq:BackgroundPreservingKVModRLambdaBC}
{\hat \eL}_X \Lambda = - [ \theta_X , \Lambda ]~, \quad {\hat \eL}_X B = - [ \theta_X , B ]~, \quad {\hat \eL}_X C = - [ \theta_X , C ]~.
\end{equation}

If ${\hat \fk}$ is to be a Lie superalgebra then ${\hat \fk}_{\bar 0}$ must be a Lie algebra. The bracket on ${\hat \fk}_{\bar 0}$ is defined such that $[{\hat \fk}_{\bar 0}^{(KV)},{\hat \fk}_{\bar 0}^{(KV)}]$ corresponds to the Lie bracket of vector fields, $[{\hat \fk}_{\bar 0}^{(KV)},{\hat \fk}_{\bar 0}^{(R)}] =0$ and $[{\hat \fk}_{\bar 0}^{(R)},{\hat \fk}_{\bar 0}^{(R)}]$ corresponds to the commutator of endomorphisms. 

Obviously $\fK(M)$ is a Lie algebra with respect to the Lie bracket of vector fields (i.e. $\eL_{[X,Y]} g = [ \eL_X , \eL_Y ] g = 0$, for all $X,Y \in \fK(M)$, so $[X,Y] \in \fK(M)$). Furthermore, for any  $X,Y \in {\hat \fk}_{\bar 0}^{(KV)}$, we have  
\begin{align}\label{eq:KSAEvenKVLABeta}
{\hat \eL}_{[X,Y]} \beta &= [ {\hat \eL}_X , {\hat \eL}_Y ] \beta - [ F(X,Y) , \beta ]~, \nonumber \\
&= - {\hat \eL}_X [ \theta_Y , \beta ] + {\hat \eL}_Y [ \theta_X , \beta ]  - [ F(X,Y) , \beta ]~, \nonumber \\
&= [ \theta_Y , [ \theta_X , \beta ] ] - [ \theta_X , [ \theta_Y , \beta ] ] - [ {\hat \nabla}_X \theta_Y - {\hat \nabla}_Y \theta_X + F(X,Y) , \beta ]~, \\
&= - [ [ \theta_X , \theta_Y ] + {\hat \nabla}_X \theta_Y - {\hat \nabla}_Y \theta_X + F(X,Y) , \beta ]~, \nonumber \\
&= - [ \theta_{[X,Y]} , \beta ]~, \nonumber
\end{align}
and 
\begin{align}\label{eq:KSAEvenKVLAF}
\iota_{[X,Y]} F &= [ {\hat \eL}_X , \iota_Y ] F~, \nonumber \\
&= ( \rd^{\hat \nabla} \iota_X + \iota_X \rd^{\hat \nabla} ) \iota_Y F + \iota_Y [ \theta_X , F ]~, \nonumber \\
&= \rd^{\hat \nabla} \iota_X \iota_Y F + \iota_X ( \rd^{\hat \nabla} )^2 \theta_Y + \iota_Y [ \theta_X , F ]~, \nonumber \\
&= \rd^{\hat \nabla} \iota_X \iota_Y F - \iota_X [ \theta_Y , F ]+ \iota_Y [ \theta_X , F ]~, \\
&= \rd^{\hat \nabla} ( \iota_X \iota_Y F + [ \theta_X , \theta_Y ] )~, \nonumber \\
&= \rd^{\hat \nabla} ( {\hat \nabla}_X \theta_Y + [ \theta_X , \theta_Y ] )~, \nonumber \\
&= \rd^{\hat \nabla} \theta_{[X,Y]}~. \nonumber
\end{align}
The same result in \eqref{eq:KSAEvenKVLABeta} follows in exactly the same way if $\beta$ is replaced by $\theta$. We have therefore proved that ${\hat \fk}_{\bar 0}^{(KV)}$ is indeed a Lie algebra. The reason why ${\hat \fk}_{\bar 0}^{(R)}$ is a Lie algebra is because $[-,\beta]$, ${\hat \nabla}$ and $[-,\theta]$ all act as derivations over the commutator of endomorphisms. So ${\hat \fk}_{\bar 0}$ is a Lie algebra, as required.    

The action of ${\hat \fk}_{\bar 0}$ on ${\hat \fk}_{\bar 1}$ is defined by the following brackets:
\begin{equation}\label{eq:KSAEvenOddBrackets}
[ X , {\hat \epsilon} ] = {\hat \eL}_X {\hat \epsilon} + \theta_X {\hat \epsilon}~, \quad  [ \rho , {\hat \epsilon} ] = \rho {\hat \epsilon}~,
\end{equation}
for all $X \in {\hat \fk}_{\bar 0}^{(KV)}$, $\rho \in {\hat \fk}_{\bar 0}^{(R)}$ and ${\hat \epsilon} \in {\hat \fk}_{\bar 1}$. We have already established that both $ {\hat \eL}_X + \theta_X$ and $\rho$ define endomorphisms of ${\hat \fk}_{\bar 1}$. But, if ${\hat \fk}$ is to be a Lie superalgebra, ${\hat \fk}_{\bar 1}$ must be a ${\hat \fk}_{\bar 0}$-module with respect to \eqref{eq:KSAEvenOddBrackets}. Clearly ${\hat \fk}_{\bar 1}$ is a ${\hat \fk}_{\bar 0}^{(R)}$-module with respect to the second bracket in \eqref{eq:KSAEvenOddBrackets}. Furthermore, for any  $X,Y \in {\hat \fk}_{\bar 0}^{(KV)}$, $\rho \in {\hat \fk}_{\bar 0}^{(R)}$ and ${\hat \epsilon} \in {\hat \fk}_{\bar 1}$, we have  
\begin{align}\label{eq:KSAModuleKVKV}
[ {\hat \eL}_X + \theta_X , {\hat \eL}_Y + \theta_Y ] {\hat \epsilon} &= (  {\hat \eL}_{[X,Y]} + F(X,Y) + {\hat \nabla}_X \theta_Y - {\hat \nabla}_Y \theta_X + [ \theta_X , \theta_Y ] ) {\hat \epsilon}~, \nonumber \\
&= ( {\hat \eL}_{[X,Y]} + \theta_{[X,Y]} ) {\hat \epsilon}~,
\end{align}
and 
\begin{equation}\label{eq:KSAModuleKVR}
[ {\hat \eL}_X + \theta_X , \rho ] {\hat \epsilon} = ( {\hat \nabla}_X \rho + [ \theta_X , \rho ] ) {\hat \epsilon} = 0~,
\end{equation}
as required.

We must now decide how to assign the final bracket $[{\hat \fk}_{\bar 1},{\hat \fk}_{\bar 1}] \subset {\hat \fk}_{\bar 0}$. It is defined such that
\begin{equation}\label{eq:KSAOddOddBrackets}
[ {\hat \epsilon} , {\hat \epsilon} ] = \zeta({\hat \epsilon}) + \pi({\hat \epsilon})~,
\end{equation}
for all ${\hat \epsilon} \in {\hat \fk}_{\bar 1}$, in terms of some $\zeta \in \Hom( \odot^2 {\hat \fk}_{\bar 1} , {\hat \fk}_{\bar 0}^{(KV)} )$ and $\pi \in \Hom( \odot^2 {\hat \fk}_{\bar 1} , {\hat \fk}_{\bar 0}^{(R)} )$ that we would like to specify. The bracket of two different ${\hat \epsilon} , {\hat \epsilon}^\prime \in {\hat \fk}_{\bar 1}$ is then defined by polarisation:
\begin{equation}\label{eq:KSAOddOddBracketsPolarisation}
[ {\hat \epsilon} , {\hat \epsilon}^\prime ] = \half ( [ {\hat \epsilon} +  {\hat \epsilon}^\prime , {\hat \epsilon} +  {\hat \epsilon}^\prime ]  - [ {\hat \epsilon} , {\hat \epsilon} ]  - [ {\hat \epsilon}^\prime , {\hat \epsilon}^\prime ] )~.
\end{equation}
Whenever we define a quadratic map $\Phi$ on ${\hat \fS}(M)$, we will use this polarisation trick to write $\Phi ( {\hat \epsilon} , {\hat \epsilon}^\prime ) = \half ( \Phi ({\hat \epsilon} +  {\hat \epsilon}^\prime ) - \Phi ({\hat \epsilon}) - \Phi({\hat \epsilon}^\prime ) )$, for all ${\hat \epsilon} , {\hat \epsilon}^\prime \in {\hat \fS}(M)$, as a linear map on $\odot^2 {\hat \fS}(M)$. 

Using the maps defined by \eqref{eq:BilinearPhiXi} and \eqref{eq:KappaTildeXi}, for any ${\hat \epsilon} \in {\hat \fS}(M)$ , let us write
\begin{equation}\label{eq:KillingSpinorBilinears}
\varphi ({\hat \epsilon})^{ij}  = {\bar \epsilon}^i \epsilon^j~, \quad \xi ({\hat \epsilon})^{\mu\, ij} = {\tilde \xi} ({\hat \epsilon})^{\mu\, ij} + \tfrac{1}{\eN} \delta^{ij} \kappa^\mu ({\hat \epsilon}) = {\bar \epsilon}^i \Gamma^\mu \epsilon^j~.
\end{equation}
For any ${\hat \epsilon} \in {\hat \fk}_{\bar 1}$, it follows that
\footnote{Both here and often elsewhere, we will omit the parenthetical $({\hat \epsilon})$ to reduce clutter.}
\begin{align}\label{eq:DKSBilinears}
{\hat \nabla}_\mu \varphi^{ij} =&\; 2 \Lambda_\mu^{k[i} \varphi^{j]k} +2 \varepsilon_{\mu}{}^{\nu\rho} B_\nu^{k[i} \xi_\rho^{j]k} - 2 C^{k[i} \xi_\mu^{j]k}~, \nonumber \\
{\hat \nabla}_\mu \xi_\nu^{ij} =&\; -2 \Lambda_\mu^{k(i} \xi_\nu^{j)k} + 2 B_{\mu}^{k(i} \xi_{\nu}^{j)k} - 2 g_{\mu\nu} ( B_\rho^{k(i} \xi_\sigma^{j)k} g^{\rho\sigma} - C^{k(i} \varphi^{j)k} ) \\
&+ 2 \varepsilon_{\mu\nu}{}^{\rho} ( B_\rho^{k(i} \varphi^{j)k} - C^{k(i} \xi_\rho^{j)k} + \varepsilon_\rho{}^{\sigma\tau} B_\sigma^{k(i} \xi_\tau^{j)k} )~. \nonumber 
\end{align}
Contracting the second equation in \eqref{eq:DKSBilinears} with $\delta^{ij}$ then implies
\begin{equation}\label{eq:DKappa}
\nabla_\mu  \kappa_\nu = -2 \varepsilon_{\mu\nu}{}^\rho ( B_\rho^{ij} \varphi^{ij} + C^{ij} \xi_\rho^{ij} )~,
\end{equation}
for all ${\hat \epsilon} \in {\hat \fk}_{\bar 1}$. So $\kappa$ is a Killing vector. Moreover, notice that the form of $\nabla_{[\mu} \kappa_{\nu ]}$ in \eqref{eq:DKappa} is precisely the same as that of $\gamma_{\mu\nu}$ in \eqref{eq:22CocycleCondition1Solution}, which resulted from solving the first cocycle condition.

Now let us use the form of $\rho^{ij}$ in \eqref{eq:22CocycleCondition2Solution}, which resulted from solving the second cocycle condition, to define
\begin{equation}\label{eq:RhoBilinear}
\vartheta({\hat \epsilon})^{ij} = ( 4 \delta^{k[i} C^{j]l} + \half \Omega^{ijkl} )\varphi({\hat \epsilon})^{kl} + ( 4 \delta^{k[i} B_\mu^{j]l}  + \delta^{kl} ( - \Lambda_\mu^{ij} + B_\mu^{ij} ) ) \xi({\hat \epsilon})^{\mu\, kl}~,
\end{equation}
for all ${\hat \epsilon} \in {\hat \fk}_{\bar 1}$. In addition to the background data $\Lambda$, $B$ and $C$ which already appeared in \eqref{eq:Superconnection}, we have introduced also $\Omega \in \Omega^0 (M,\wedge^4 E)$ in \eqref{eq:RhoBilinear}.

From the second cocycle condition \eqref{eq:22CocycleCondition2Components1}, which we solved using the data in \eqref{eq:22CocycleCondition1Solution} and \eqref{eq:22CocycleCondition2Solution}, by replacing ${\hat s} \in {\hat S}$ with ${\hat \epsilon} \in {\hat \fk}_{\bar 1}$, $\gamma_{\mu\nu}$ with $\nabla_{[\mu} \kappa_{\nu ]}$ and $\rho^{ij}$ with $\vartheta^{ij}$ as above, it follows that
\begin{align}\label{eq:KSAOddOddOdd}
0 =&\; \kappa({\hat \epsilon})^\mu \beta_\mu^{ij} \epsilon^j + \tfrac{1}{4} \nabla_\mu \kappa({\hat \epsilon})_\nu \Gamma^{\mu\nu} \epsilon^i + \vartheta({\hat \epsilon})^{ij} \epsilon^j~, \nonumber \\ 
=&\;  {\hat \eL}_{\kappa({\hat \epsilon})} \epsilon^i + \vartheta({\hat \epsilon})^{ij} \epsilon^j~, 
\end{align}
for all ${\hat \epsilon} \in {\hat \fk}_{\bar 1}$. 

We would like to interpret \eqref{eq:KSAOddOddOdd} as being precisely the $[{\bar 1}{\bar 1}{\bar 1}]$ component of the Jacobi identity for ${\hat \fk}$, which is (via polarisation) equivalent to
\begin{equation}\label{eq:KSAOddOddOdd2}
[[{\hat \epsilon},{\hat \epsilon}],{\hat\epsilon}] = {\hat \eL}_{\zeta({\hat \epsilon})} {\hat \epsilon} + \theta_{\zeta({\hat \epsilon})} {\hat \epsilon} + \pi({\hat \epsilon}) {\hat \epsilon}= 0~, 
\end{equation}
for all ${\hat \epsilon} \in {\hat \fk}_{\bar 1}$. So, as linear maps on $\odot^2 {\hat \fk}_{\bar 1}$, we ought to identify
\begin{equation}\label{eq:KSAOddOddBracketsData}
\zeta = \kappa~, \quad \pi = \vartheta - \theta_\kappa~, 
\end{equation}
in \eqref{eq:KSAOddOddBrackets}. But this requires $\kappa \in {\hat \fk}_{\bar 0}^{(KV)}$ and $\vartheta - \theta_\kappa \in {\hat \fk}_{\bar 0}^{(R)}$. Consequently, we must insist that
\begin{align}\label{eq:KappaThetaBackgroundPreserving}
{\hat \eL}_\kappa \beta = - [ \theta_\kappa , \beta ]~, \quad \iota_\kappa F &=  \rd^{\hat \nabla} \theta_\kappa~, \quad {\hat \eL}_\kappa \theta = - [ \theta_\kappa , \theta ]~, \nonumber \\
[ \vartheta , \beta ] = [ \theta_\kappa , \beta ]~, \quad  {\hat \nabla} \vartheta &= {\hat \nabla} \theta_\kappa~, \quad [ \vartheta , \theta ] = [ \theta_\kappa , \theta ]~,  
\end{align}
for all ${\hat \epsilon} \in {\hat \fk}_{\bar 1}$. A direct consequence of the conditions in the second line of \eqref{eq:KappaThetaBackgroundPreserving} is that we can replace everywhere in the first line $\theta_\kappa$ (whose particulars are hitherto unknown to us) with $\vartheta$ (defined by \eqref{eq:RhoBilinear}). 

So, given a solution of \eqref{eq:KappaThetaBackgroundPreserving}, we have so far established that the $[{\bar 0}{\bar 0}{\bar 0}]$ (${\hat \fk}_{\bar 0}$ is a Lie algebra), $[{\bar 0}{\bar 0}{\bar 1}]$ (${\hat \fk}_{\bar 1}$ is a ${\hat \fk}_{\bar 0}$-module) and $[{\bar 1}{\bar 1}{\bar 1}]$ components of the Jacobi identity for ${\hat \fk}$ are satisfied identically. It only remains to check the $[{\bar 0}{\bar 1}{\bar 1}]$ component, which says that the map $\odot^2 {\hat \fk}_{\bar 1} \rightarrow {\hat \fk}_{\bar 0}$ defined by the odd-odd bracket \eqref{eq:KSAOddOddBrackets} must be equivariant under the action of ${\hat \fk}_{\bar 0}$. This means that the $\odot^2 {\hat \fk}_{\bar 1} \rightarrow {\hat \fk}_{\bar 0}^{(KV)}$ part must be ${\hat \fk}_{\bar 0}^{(KV)}$-equivariant and ${\hat \fk}_{\bar 0}^{(R)}$-invariant (since $[{\hat \fk}_{\bar 0}^{(R)},{\hat \fk}_{\bar 0}^{(KV)}] =0$) while the $\odot^2 {\hat \fk}_{\bar 1} \rightarrow {\hat \fk}_{\bar 0}^{(R)}$ part must be ${\hat \fk}_{\bar 0}^{(R)}$-equivariant and ${\hat \fk}_{\bar 0}^{(KV)}$-invariant (since $[{\hat \fk}_{\bar 0}^{(KV)},{\hat \fk}_{\bar 0}^{(R)}] =0$). 

For any $X \in \fK(M)$, $\rho \in \Omega^0(M,\fso(E))$ and ${\hat \epsilon} \in {\hat \fS}(M)$, we have the identities
\begin{equation}\label{eq:EvenOddOddJacobiKappa}
[ X , \kappa ({\hat \epsilon}) ] = 2 \kappa ( \eL_X {\hat \epsilon} , {\hat \epsilon} )~, \quad \kappa ( \rho {\hat \epsilon} , {\hat \epsilon} ) =0~.
\end{equation}
The second identity in \eqref{eq:EvenOddOddJacobiKappa} implies that $\kappa : \odot^2 {\hat \fk}_{\bar 1} \rightarrow {\hat \fk}_{\bar 0}^{(KV)}$ is ${\hat \fk}_{\bar 0}^{(R)}$-invariant. It also implies $\kappa ( \eL_X {\hat \epsilon} , {\hat \epsilon} ) = \kappa ( {\hat \eL}_X {\hat \epsilon} + \theta_X {\hat \epsilon} , {\hat \epsilon} )$ in the first identity, which therefore proves that $\kappa : \odot^2 {\hat \fk}_{\bar 1} \rightarrow {\hat \fk}_{\bar 0}^{(KV)}$ is ${\hat \fk}_{\bar 0}^{(KV)}$-equivariant.

For any $X \in {\hat \fk}_{\bar 0}^{(KV)}$, $\rho \in {\hat \fk}_{\bar 0}^{(R)}$ and ${\hat \epsilon} \in {\hat \fS}(M)$, we also have the identities
\begin{align}\label{eq:EvenOddOddJacobiVartheta}
{\hat \nabla}_X \vartheta ({\hat \epsilon})^{ij} + [ \theta_X , \vartheta ({\hat \epsilon}) ]^{ij} &= 2 \vartheta ( {\hat \eL}_X {\hat \epsilon} + \theta_X {\hat \epsilon} , {\hat \epsilon} )^{ij} + \half ( {\hat \nabla}_X \Omega^{ijkl} + 4 \theta_X^{m[i} \Omega^{jkl]m} ) \varphi ({\hat \epsilon})^{kl}~, \nonumber \\
[ \rho , \vartheta ({\hat \epsilon}) ]^{ij}  &= 2 \vartheta ( \rho {\hat \epsilon} , {\hat \epsilon} )^{ij} + 2 \rho^{m[i} \Omega^{jkl]m}  \varphi^{kl} ({\hat \epsilon})~,
\end{align}
and
\begin{equation}\label{eq:EvenOddOddJacobiTheta}
{\hat \nabla}_X \theta_{\kappa({\hat \epsilon})} + [ \theta_X ,  \theta_{\kappa({\hat \epsilon})} ] = 2 \theta_{\kappa ( \eL_X {\hat \epsilon} , {\hat \epsilon} )}~, \quad [ \rho , \theta_{\kappa({\hat \epsilon})} ] = 0 = \theta_{\kappa ( \rho {\hat \epsilon} , {\hat \epsilon} )}~,
\end{equation}
which follow using \eqref{eq:BackgroundPreservingKVModRTheta2} and \eqref{eq:EvenOddOddJacobiKappa}. Subtracting the first identity in \eqref{eq:EvenOddOddJacobiTheta} from the first identity in \eqref{eq:EvenOddOddJacobiVartheta}, then imposing the conditions in the second line of \eqref{eq:KappaThetaBackgroundPreserving}, we see that $\pi : \odot^2 {\hat \fk}_{\bar 1} \rightarrow {\hat \fk}_{\bar 0}^{(R)}$ is ${\hat \fk}_{\bar 0}^{(KV)}$-invariant provided
\begin{equation}\label{eq:OmegaKVInvariance}
{\hat \nabla}_X \Omega = - \theta_X \cdot \Omega~,
\end{equation}
for all $X \in {\hat \fk}_{\bar 0}^{(KV)}$, where $(K \cdot \Omega )^{ijkl} := 4 K^{m[i} \Omega^{jkl]m}$, for any $K \in \Omega^0 (M,\fso(E))$. Finally, using the remaining identities in \eqref{eq:EvenOddOddJacobiTheta} together with the second identity in \eqref{eq:EvenOddOddJacobiVartheta} and imposing the conditions in the second line of \eqref{eq:KappaThetaBackgroundPreserving}, we see that $\pi : \odot^2 {\hat \fk}_{\bar 1} \rightarrow {\hat \fk}_{\bar 0}^{(R)}$ is indeed ${\hat \fk}_{\bar 0}^{(R)}$-equivariant provided
\begin{equation}\label{eq:OmegaRInvariance}
\rho \cdot \Omega =0~,
\end{equation}
for all $\rho \in {\hat \fk}_{\bar 0}^{(R)}$. It should be noted that the two conditions \eqref{eq:OmegaKVInvariance} and \eqref{eq:OmegaRInvariance} are precisely of the form we would expect from \eqref{eq:KSAEvenKV} and \eqref{eq:KSAEvenR} for an additional piece of background data, in this case an element of $\Omega^0 (M,\wedge^4 E)$, that should be \lq preserved up to R-symmetry'. 

In summary, we have shown that ${\hat \fk}$ is indeed a Lie superalgebra provided, \eqref{eq:KappaThetaBackgroundPreserving}, \eqref{eq:OmegaKVInvariance} and \eqref{eq:OmegaRInvariance} are satisfied. We could, of course, have defined the $\pi$ part of \eqref{eq:KSAOddOddBrackets} to be identically zero (as it was originally in \eqref{eq:PoincareOddOdd} for ${\hat \fp}$). In that case, we simply require $\vartheta ({\hat \epsilon}) = \theta_{\kappa ({\hat \epsilon})}$, for all ${\hat \epsilon} \in {\hat \fk}_{\bar 1}$, and need only concern ourselves with solving the conditions in the first line of \eqref{eq:KappaThetaBackgroundPreserving}. Even with this simplification, solving \eqref{eq:KappaThetaBackgroundPreserving} for arbitrary $\eN$ is no mean feat. So let us restrict attention henceforth to the more manageable $\eN=1$ and $\eN=2$ cases.

\subsection{\texorpdfstring{$\eN=1$}{N=1}}
\label{sec:Nequals1KSA}

In this somewhat trivial case, the generic Killing spinor equation defined by \eqref{eq:Superconnection} reduces to the $\eN=1$ case of \eqref{eq:KillingSpinorEquationNNot2Rinvariant}, involving only $c \in \Omega^0 (M)$. All the $\fso(E)$-valued data $A$, $\Lambda$, $B$, $\theta$ and $\vartheta$, together with the $\wedge^4 E$-valued $\Omega$, vanish identically. 

The only non-trivial condition remaining in \eqref{eq:KappaThetaBackgroundPreserving} is 
\begin{equation}\label{eq:cKappaInvariance}
\eL_\kappa c =0~,
\end{equation}
for all ${\hat \epsilon} \in {\hat \fk}_{\bar 1}$. For $\eN=1$, the identity \eqref{eq:DKappa} becomes
\begin{equation}\label{eq:DKappaNEqualsOne}
\nabla_\mu  \kappa_\nu = -2 c \varepsilon_{\mu\nu}{}^\rho \kappa_\rho~,
\end{equation}
for all ${\hat \epsilon} \in {\hat \fk}_{\bar 1}$. Acting with $\varepsilon^{\mu\nu\sigma} \nabla_\sigma$ on \eqref{eq:DKappaNEqualsOne} then implies \eqref{eq:cKappaInvariance} and we are done.

\subsection{\texorpdfstring{$\eN=2$}{N=2} without R-symmetry}
\label{sec:Nequals2WithoutRsymmetryKSA}

In this case, the generic Killing spinor equation defined by \eqref{eq:Superconnection} reduces to \eqref{eq:KillingSpinorEquationTrivialRsymmetry}, involving only $B \in \Omega^1 (M)$ and ${\tilde C} \in \Omega^0 (M, \odot^2_0 E )$. In the absence of R-symmetry, the data $A$ and $\theta$ must be omitted, while $\Omega$ is identically zero because $\eN=2$. Since $\Lambda = -B$ here, $\vartheta$ in \eqref{eq:RhoBilinear} also vanishes identically. 

This leaves us with only the first condition in \eqref{eq:KappaThetaBackgroundPreserving}, which is equivalent to
\begin{equation}\label{eq:BTildeCKappaInvariance}
\eL_\kappa B = 0~, \quad \eL_\kappa {\tilde C} = 0~,
\end{equation}
for all ${\hat \epsilon} \in {\hat \fk}_{\bar 1}$. 

For $\eN=2$ without R-symmetry, the identities \eqref{eq:DKSBilinears} and \eqref{eq:DKappa} are equivalent to
\begin{align}\label{eq:DKSBilinearsNEqualsTwoWithoutRsymmetry}
\nabla_\mu \varphi =&\; -2 \varepsilon_{\mu}{}^{\nu\rho} B_\nu \kappa_\rho - 2 \varepsilon^{ij} {\tilde C}^{ik} {\tilde \xi}_\mu^{jk}~, \nonumber \\
\nabla_\mu {\tilde \xi}_\nu^{ij} =&\; 4 B_{( \mu} \varepsilon^{k(i} {\tilde \xi}_{\nu )}^{j)k} - \varepsilon_{\mu\nu}{}^{\rho} {\tilde C}^{ij} \kappa_\rho - g_{\mu\nu} \varepsilon^{k(i} ( 2 {\tilde \xi}_\rho^{j)k} B^\rho + \varphi {\tilde C}^{j)k} )~, \\
\nabla_\mu  \kappa_\nu =&\; -2 \varepsilon_{\mu\nu}{}^\rho ( B_\rho \varphi + {\tilde C}^{ij} {\tilde \xi}_\rho^{ij} )~, \nonumber
\end{align}
for all ${\hat \epsilon} \in {\hat \fk}_{\bar 1}$, where $\varphi := \varepsilon^{ij} \varphi^{ij}$. In the derivation of the second line in \eqref{eq:DKSBilinearsNEqualsTwoWithoutRsymmetry}, we have used the identity  
\begin{equation}\label{eq:TracelessSymmetricProduct}
{\tilde X}^{k(i} {\tilde Y}^{j)k} = \half \delta^{ij} {\tilde X}^{kl} {\tilde Y}^{kl}~,
\end{equation}
which holds for any ${\tilde X}, {\tilde Y} \in \odot^2_0 E$ when $\dim E =2$. Acting with $\varepsilon^{\mu\nu\sigma} \nabla_\sigma$ on the second identity in \eqref{eq:DKSBilinearsNEqualsTwoWithoutRsymmetry} implies the second condition in \eqref{eq:BTildeCKappaInvariance}. 

Using the Fierz identity \eqref{eq:FierzHatS}, one can derive the following useful identities 
\begin{equation}\label{eq:TildeXiDotKappa}
{\tilde \xi}_\mu^{ij} \kappa^\mu = 0~, \quad \kappa_\mu \kappa^\mu = - \varphi^2~,
\end{equation}
for all ${\hat \epsilon} \in  {\hat \fS}(M)$. Contracting $\kappa^\mu$ with the first line in \eqref{eq:DKSBilinearsNEqualsTwoWithoutRsymmetry}, and using the first identity in \eqref{eq:TildeXiDotKappa} to get rid of the second term on the right hand side, then implies $\eL_\kappa \varphi =0$, for all ${\hat \epsilon} \in {\hat \fk}_{\bar 1}$. Taking the $[\mu\nu ]$ skewsymmetric part of the second line in \eqref{eq:DKSBilinearsNEqualsTwoWithoutRsymmetry} and contracting with $\kappa^\mu$ further implies that $\iota_\kappa \rd {\tilde \xi}^\flat =0$. Together with the first identity in \eqref{eq:TildeXiDotKappa}, which can be read as $\iota_\kappa {\tilde \xi}^\flat =0$, it follows that $\eL_\kappa {\tilde \xi} =0$, for all ${\hat \epsilon} \in {\hat \fk}_{\bar 1}$. In addition, obviously $\eL_\kappa \kappa = [\kappa , \kappa ] =0$. So we see that, for all ${\hat \epsilon} \in {\hat \fk}_{\bar 1}$, $\eL_\kappa$ annihilates $\varphi$, ${\tilde \xi}$ and $\kappa$.

Consequently, acting with $\eL_\kappa$ on each identity in \eqref{eq:DKSBilinearsNEqualsTwoWithoutRsymmetry} tells us respectively that
\begin{equation}\label{eq:LKappaB}
( \eL_\kappa B )_{[\mu} \kappa_{\nu ]} = 0~, \quad ( \eL_\kappa B )^\rho  \varepsilon^{k(i} ( 2 g_{\rho( \mu} {\tilde \xi}_{\nu )}^{j)k} - g_{\mu\nu} {\tilde \xi}_\rho^{j)k} ) = 0~, \quad \varphi \eL_\kappa B =0~,
\end{equation}
for all ${\hat \epsilon} \in {\hat \fk}_{\bar 1}$. If $\eL_\kappa B = 0$ then the first condition in \eqref{eq:BTildeCKappaInvariance} is satisfied and we are done. If $\eL_\kappa B \neq 0$ then the first equation in \eqref{eq:LKappaB} tells us that $\eL_\kappa B$ and $\kappa$ must be collinear. Substituting this into the second equation in \eqref{eq:LKappaB} implies (using the first identity in \eqref{eq:TildeXiDotKappa}) that $\varepsilon^{k(i} \kappa_{( \mu} {\tilde \xi}_{\nu )}^{j)k} =0$. Contracting this equation with $\varepsilon^{jl}$ then implies $\kappa_{( \mu} {\tilde \xi}_{\nu )}^{il} =0$. But we also have from the third equation in \eqref{eq:LKappaB} that $\varphi =0$, which implies that $\epsilon^1$ and $\epsilon^2$ must be collinear. Consequently, we can write $\epsilon^i = \alpha^i \epsilon$, for some $\alpha \in E$ and $\epsilon \in S$, at the point in $M$ at which $\eL_\kappa B \neq 0$ (both $\alpha$ and $\epsilon$ must be non-zero since $\kappa \neq 0$). It follows that ${\tilde \xi}^{ij} = ( | \alpha |^{-2}  \alpha^i \alpha^j - \half \delta^{ij} )\kappa$. So $\kappa_{( \mu} {\tilde \xi}_{\nu )}^{ij} =0$ implies $| \alpha |^{-2}  \alpha^i \alpha^j = \half \delta^{ij}$ which, by contracting say with $\alpha^j$, implies the contradiction $\alpha =0$. So indeed $\eL_\kappa B = 0$, as required.

\subsection{\texorpdfstring{$\eN=2$}{N=2} with R-symmetry}
\label{sec:Nequals2WithRsymmetryKSA}

In this case, we have a non-trivial R-symmetry generated by ${\hat \fk}_{\bar 0}^{(R)}$. Since $\fso(E)$ here is abelian, \eqref{eq:KSAEvenR} tells us that ${\hat \fk}_{\bar 0}^{(R)}$ consists of constant elements $\rho \in \Omega^0(M,\fso(E))$ for which $[ \rho , \beta ] =0$. So any supersymmetric background whose Killing superalgebra admits a non-trivial R-symmetry of this type must be R-invariant, with Killing spinor equation corresponding to \eqref{eq:KillingSpinorEquationNIs2Rinvariant}, and ${\hat \fk}_{\bar 0}^{(R)} \cong \fso(E)$.

The generic Killing spinor equation defined by \eqref{eq:Superconnection} reduces to \eqref{eq:KillingSpinorEquationNIs2Rinvariant} by identifying $A-\Lambda = a$, $B =b$, $C^{ij} = \delta^{ij} c$. $\Omega$ is again identically zero because $\eN=2$ and $\vartheta^{ij} = \varepsilon^{ij} \vartheta$ in \eqref{eq:RhoBilinear} with
\begin{equation}\label{eq:RhoBilinearNequals2}
\vartheta = 2 c \varphi - b_\kappa - \Lambda_\kappa~,
\end{equation}
for all ${\hat \epsilon} \in {\hat \fk}_{\bar 1}$. In terms of this data, the conditions in the first line of \eqref{eq:KappaThetaBackgroundPreserving} which do not involve $\theta$ are equivalent to
\begin{equation}\label{eq:LambdaBcFThetaKappaInvariance}
\eL_\kappa \Lambda = 0~, \quad \eL_\kappa b = 0~, \quad \eL_\kappa c = 0~, \quad \eL_\kappa a = \rd \Theta~, 
\end{equation}
for all ${\hat \epsilon} \in {\hat \fk}_{\bar 1}$, where
\begin{equation}\label{eq:ThetaNequals2}
\Theta := \vartheta + A_\kappa = 2c\varphi + a_\kappa - b_\kappa~.
\end{equation}

For $\eN=2$ with R-symmetry, the identities \eqref{eq:DKSBilinears} and \eqref{eq:DKappa} are equivalent to
\begin{align}\label{eq:DKSBilinearsNEqualsTwoWithRsymmetry}
\nabla_\mu \varphi =&\; -2 \varepsilon_{\mu}{}^{\nu\rho} b_\nu \kappa_\rho~, \nonumber \\
\nabla_\mu {\tilde \xi}_\nu^{ij} =&\;  2 ( a_\mu + b_\mu ) \varepsilon^{k(i} {\tilde \xi}_{\nu }^{j)k} - 2 \varepsilon_{\mu\nu}{}^{\rho} ( c {\tilde \xi}_\rho^{ij} - \varepsilon_\rho{}^{\sigma\tau} b_\sigma \varepsilon^{k(i} {\tilde \xi}_{\tau}^{j)k}  ) - 2 g_{\mu\nu} b^\rho \varepsilon^{k(i}  {\tilde \xi}_\rho^{j)k}~,  \\ 
\nabla_\mu  \kappa_\nu =&\; -2 \varepsilon_{\mu\nu}{}^\rho ( b_\rho \varphi + c \kappa_\rho )~, \nonumber
\end{align}
for all ${\hat \epsilon} \in {\hat \fk}_{\bar 1}$.

Acting with $\varepsilon^{\mu\nu\rho} \nabla_\rho$ on the third identity in \eqref{eq:DKSBilinearsNEqualsTwoWithRsymmetry} implies $\eL_\kappa c = - ( \nabla_\mu b^\mu ) \varphi$, while acting with $\varepsilon_\rho{}^{\mu\nu} \nabla_\nu$ on the first identity in \eqref{eq:DKSBilinearsNEqualsTwoWithRsymmetry} implies $( \eL_\kappa b )_\rho = ( \nabla_\mu b^\mu ) \kappa_\rho$. At a point in $M$, if $\nabla_\mu b^\mu \neq 0$, \eqref{eq:LambdaBcFThetaKappaInvariance} therefore implies both $\varphi =0$ and $\kappa =0$, which together imply ${\hat \epsilon} =0$. Being a Killing spinor, this means that ${\hat \epsilon}$ is zero everywhere on $M$. Given that the supersymmetric backgrounds we are dealing with admit, by definition, at least one non-zero Killing spinor, we deduce that the second and third conditions in \eqref{eq:LambdaBcFThetaKappaInvariance} are satisfied if and only if we impose 
\begin{equation}\label{eq:DivBZero}
\nabla_\mu b^\mu = 0~,
\end{equation}
everywhere on $M$.

Using the Fierz identity \eqref{eq:FierzHatS}, one can prove that 
\begin{equation}\label{eq:TildeXiProduct}
4 {\tilde \xi}_\mu^{ik} {\tilde \xi}_\nu^{jk} = \delta^{ij} ( \kappa_\mu \kappa_\nu + g_{\mu\nu} \varphi^2 ) - \varphi \varepsilon^{ij} \varepsilon_{\mu\nu\rho} \kappa^\rho~,
\end{equation}
for all ${\hat \epsilon} \in  {\hat \fS}(M)$. Acting with $\varepsilon^{\mu\nu\rho} \nabla_\rho$ on the second identity in \eqref{eq:DKSBilinearsNEqualsTwoWithRsymmetry} implies 
\begin{equation}\label{eq:DivdTildeXi}
2 {\tilde \xi}_\mu^{ij} \nabla^\mu c - ( 4c b^\mu - \varepsilon^{\mu\nu\rho} \nabla_\nu ( a_\rho - b_\rho ) ) \varepsilon^{k(i} {\tilde \xi}_{\mu}^{j)k} = 0~,
\end{equation}
for all ${\hat \epsilon} \in {\hat \fk}_{\bar 1}$. Contracting \eqref{eq:DivdTildeXi} with ${\tilde \xi}_\nu^{ij}$ and using \eqref{eq:TildeXiProduct} then implies
\begin{equation}\label{eq:LKappaA}
2 \kappa_\nu \eL_\kappa c + 2 \varphi^2  \nabla_\nu c - 4 c  \varphi \varepsilon_{\nu\rho\sigma} b^\rho \kappa^\sigma + 2 \varphi \nabla_{[ \nu} ( a_{\rho ]} - b_{\rho ]} ) \kappa^\rho  = 0~,
\end{equation}
for all ${\hat \epsilon} \in {\hat \fk}_{\bar 1}$. We have already established that $\eL_\kappa c =0$ in the first term, as a consequence of \eqref{eq:DivBZero}. Using the first identity in \eqref{eq:DKSBilinearsNEqualsTwoWithRsymmetry}, the second and third terms in \eqref{eq:LKappaA} can be written $\varphi \nabla_\nu ( 2 c \varphi )$. In terms of $\Theta$ in \eqref{eq:ThetaNequals2}, \eqref{eq:LKappaA} can therefore be written
\begin{equation}\label{eq:LKappaA2}
( \rd \Theta - \eL_\kappa a ) \varphi = 0~,
\end{equation}
for all ${\hat \epsilon} \in {\hat \fk}_{\bar 1}$. In deriving \eqref{eq:LKappaA2}, we have used that $\eL_\kappa b =0$ due to \eqref{eq:DivBZero}.

Contracting $\kappa^\mu$ with the first identity in \eqref{eq:DKSBilinearsNEqualsTwoWithRsymmetry} implies $\eL_\kappa \varphi =0$, for all ${\hat \epsilon} \in {\hat \fk}_{\bar 1}$. Contracting $\kappa^\mu$ with the $[\mu\nu ]$ skewsymmetric part of the second identity in \eqref{eq:DKSBilinearsNEqualsTwoWithRsymmetry} reveals that 
\begin{equation}\label{eq:LKappaTildeXi}
\eL_\kappa {\tilde \xi}_\nu^{ij}= 2 \Theta \varepsilon^{k(i} {\tilde \xi}_{\nu}^{j)k}~,
\end{equation}
for all ${\hat \epsilon} \in {\hat \fk}_{\bar 1}$, using the first identity in \eqref{eq:TildeXiDotKappa} (which remains valid here). In addition, obviously $\eL_\kappa \kappa = [\kappa , \kappa ] =0$. We now know how $\eL_\kappa$ acts on all the data in \eqref{eq:DKSBilinearsNEqualsTwoWithRsymmetry} except $a$. Acting with $\eL_\kappa$ on the second identity in \eqref{eq:DKSBilinearsNEqualsTwoWithRsymmetry}, and using \eqref{eq:LKappaTildeXi}, then implies
\begin{equation}\label{eq:LKappaA3}
( \rd \Theta -  \eL_\kappa a  ) \otimes {\tilde \xi}^{ij} =0~,
\end{equation}
for all ${\hat \epsilon} \in {\hat \fk}_{\bar 1}$. Thus, if $\eL_\kappa a \neq \rd \Theta$ at a point in $M$, \eqref{eq:LKappaA2} and \eqref{eq:LKappaA3} tell us that $\varphi = 0$ and ${\tilde \xi}^{ij} =0$. Assuming ${\hat \epsilon} \in {\hat \fk}_{\bar 1}$ is not identically zero, $\varphi =0$ means $\epsilon^i = \alpha^i \epsilon$, for some non-zero $\alpha \in E$ and non-zero $\epsilon \in S$ at the point in $M$ we are dealing with. It follows that ${\tilde \xi}^{ij} = ( | \alpha |^{-2}  \alpha^i \alpha^j - \half \delta^{ij} )\kappa$, with $\kappa \neq 0$. So then ${\tilde \xi}^{ij} =0$ implies $| \alpha |^{-2}  \alpha^i \alpha^j = \half \delta^{ij}$ which, as we saw before, implies the contradiction $\alpha =0$. So indeed $\eL_\kappa a = \rd \Theta$, as required. 

Since $\Lambda$ is completely absent from \eqref{eq:DKSBilinearsNEqualsTwoWithRsymmetry}, clearly we cannot expect to derive the first condition $\eL_\kappa \Lambda =0$ in \eqref{eq:LambdaBcFThetaKappaInvariance}. However, having proved that $\eL_\kappa b =0$ as a consequence of \eqref{eq:DivBZero}, taking $\Lambda$ to be proportional to $b$ (or even zero) would be sufficient with regard to the existence of the Killing superalgebra. For example, by fixing $\Lambda = b$ one recovers the form of the Killing spinor equation in (4.3) of \cite{Alkac:2014hwa}.


The only remaining conditions in \eqref{eq:KappaThetaBackgroundPreserving} we have yet to solve are the ones involving $\theta^{ij} = \varepsilon^{ij} \theta$, which are equivalent to
\begin{equation}\label{eq:ThetaKappaInvarianceVartheta}
\eL_\kappa \theta = 0~, \quad \rd \vartheta = \rd \theta_\kappa~,
\end{equation}
for all ${\hat \epsilon} \in {\hat \fk}_{\bar 1}$. 

The second equation in \eqref{eq:ThetaKappaInvarianceVartheta} simply identifies $\theta_\kappa$ with $\vartheta$ in \eqref{eq:RhoBilinearNequals2}, up to an arbitrary constant linear map $\pi : \odot^2 {\hat \fk}_{\bar 1} \rightarrow {\hat \fk}_{\bar 0}^{(R)}$. Recall from \eqref{eq:2extendedMaximalSupersymmetryConditionsWithRsymmetryCzero} that any R-invariant maximally supersymmetric background must obey $\nabla_\mu b_\nu = 2c \varepsilon_{\mu\nu}{}^\rho b_\rho$, with $c$ constant. Combining this with \eqref{eq:DKSBilinearsNEqualsTwoWithRsymmetry} implies $\rd ( 2c \varphi - b_\kappa ) =0$, for all ${\hat \epsilon} \in {\hat \fk}_{\bar 1}$. So, at least for the R-invariant maximally supersymmetric backgrounds, we can identify  
\begin{equation}\label{eq:PiThetaMaximalSUSY}
\pi = 2c \varphi - b_\kappa~, \quad \theta_\kappa = - \Lambda_\kappa~,
\end{equation}
for all ${\hat \epsilon} \in {\hat \fk}_{\bar 1}$. If we use \eqref{eq:PiThetaMaximalSUSY} to fix $\theta = -\Lambda$, then the first condition in \eqref{eq:ThetaKappaInvarianceVartheta} is satisfied using $\eL_\kappa \Lambda =0$. 

If one does not assume maximal supersymmetry, the natural question is whether the odd-odd bracket can be taken to land in ${\hat \fk}_{\bar 0}^{(KV)}$ alone, i.e. whether we can take $\pi =0$ so that $[ {\hat \epsilon} , {\hat \epsilon} ] = \kappa ({\hat \epsilon})$. This requires $\theta_\kappa = \vartheta$, for all ${\hat \epsilon} \in {\hat \fk}_{\bar 1}$, and therefore that the quadratic map $\vartheta$ in \eqref{eq:RhoBilinearNequals2} factors through $\kappa : \odot^2 {\hat \fk}_{\bar 1} \rightarrow {\hat \fk}_{\bar 0}^{(KV)}$. The terms $b_\kappa$ and $\Lambda_\kappa$ in $\vartheta$ are manifestly linear in $\kappa$, so the only issue is the term $2c\varphi$. In what follows, we extend $\varphi$ and $\kappa$ to linear maps on $\odot^2 {\hat \fk}_{\bar 1}$ by polarisation. Since the identities \eqref{eq:DKSBilinearsNEqualsTwoWithRsymmetry} are linear in the bilinears, they continue to hold for $\varphi(\Sigma)$ and $\kappa(\Sigma)$, for all $\Sigma \in \odot^2 {\hat \fk}_{\bar 1}$. Taking the Hodge dual of the third identity in \eqref{eq:DKSBilinearsNEqualsTwoWithRsymmetry} gives
\begin{equation}\label{eq:BVarphi}
\varphi \, b = \tfrac14 {\star \rd \kappa} - c \kappa~, \qquad \text{where} \quad ( {\star \rd \kappa} )_\rho := \half \varepsilon_\rho{}^{\mu\nu} ( \rd \kappa )_{\mu\nu}~.
\end{equation}
If $|b|^2 \neq 0$, contracting \eqref{eq:BVarphi} with $b$ and substituting into \eqref{eq:RhoBilinearNequals2} gives
\begin{equation}\label{eq:RhoBilinearNequals2ThetaKappa}
\vartheta = \tfrac{c}{2} |b|^{-2} \varepsilon^{\mu\nu\rho} b_\mu \nabla_\nu \kappa_\rho - 2 c^2 |b|^{-2} b_\kappa  - b_\kappa - \Lambda_\kappa~,
\end{equation}
which is manifestly a linear function of $\kappa$. But \eqref{eq:BVarphi} determines $\varphi$ in terms of $\kappa$ wherever $b \neq 0$, whatever the norm of $b$: if $|b|^2 =0$ one simply contracts \eqref{eq:BVarphi} with any vector $w$ such that $g(w,b) \neq 0$ (for instance a null vector with $g(w,b) = 1$). The following lemma makes this precise and identifies the only case in which $\varphi$ fails to factor through $\kappa$.

For the purposes of the lemma, let $f := \rd a$ denote the curvature of the abelian R-symmetry gauge field $a$ in \eqref{eq:KillingSpinorEquationNIs2Rinvariant}. If $b=0$, the supercurvature \eqref{eq:SupercurvatureDecomposition} of the Killing spinor equation \eqref{eq:KillingSpinorEquationNIs2Rinvariant} reduces, using \eqref{eq:SupercurvatureComponentsUVST} with $B=0$ and $C^{ij} = c \delta^{ij}$, to
\begin{equation}\label{eq:IntegrabilityBzero}
\mathscr{R}_{\mu\nu}^{ij} = f_{\mu\nu} \varepsilon^{ij} \mathbb{1} + \delta^{ij} M_{\mu\nu\rho} \Gamma^\rho~, \qquad M_{\mu\nu\rho} := \tfrac{1}{4} R_{\mu\nu\sigma\tau} \varepsilon_\rho{}^{\sigma\tau} + 2 g_{\rho[\mu} \nabla_{\nu ]} c + 2 \varepsilon_{\mu\nu\rho} c^2~.
\end{equation}
Using the Fierz identity \eqref{eq:FierzHatS}, one finds
\begin{equation}\label{eq:IntegrabilityFierz}
{\bar \epsilon}^i \mathscr{R}_{\mu\nu}^{ij} \epsilon^j = f_{\mu\nu} \varphi + M_{\mu\nu\rho} \kappa^\rho~, \qquad \varepsilon^{ki} {\bar \epsilon}^k \Gamma_\rho \mathscr{R}_{\mu\nu}^{ij} \epsilon^j = M_{\mu\nu\rho} \varphi - f_{\mu\nu} \kappa_\rho~,
\end{equation}
for all ${\hat \epsilon} \in {\hat \fS}(M)$. Both sides vanish for any Killing spinor ${\hat \epsilon}$, and therefore also after polarisation on $\odot^2 {\hat \fk}_{\bar 1}$.

\begin{lem}\label{lem:VarphiKappa}
Let $M$ be connected and let $\Sigma \in \odot^2 {\hat \fk}_{\bar 1}$ be such that $\kappa(\Sigma) =0$. Then $\varphi(\Sigma)$ is constant on $M$ and $\varphi(\Sigma) \, b =0$. If $\varphi(\Sigma) \neq 0$ then $b=0$, $f=0$, $\rd c =0$ and $\mathscr{R}=0$, so the background is locally maximally supersymmetric, and $M$ is locally isometric to $\AdS_3$ if $c \neq 0$ or to $\RR^{1,2}$ if $c=0$.
\end{lem}

\begin{proof}
Setting $\kappa(\Sigma)=0$ in the first and third identities in \eqref{eq:DKSBilinearsNEqualsTwoWithRsymmetry} gives $\rd \varphi(\Sigma) =0$ and $\varphi(\Sigma) \, b =0$. Since $M$ is connected, $\varphi(\Sigma)$ is constant. If this constant is non-zero then $b=0$ everywhere on $M$, so \eqref{eq:IntegrabilityBzero} and \eqref{eq:IntegrabilityFierz} apply, and with $\kappa(\Sigma)=0$ they give $\varphi(\Sigma) f =0$ and $\varphi(\Sigma) M =0$. Hence $f=0$ and $M=0$. Contracting $M$ with $g^{\nu\rho}$ kills the first term (by the algebraic Bianchi identity) and the third, and leaves $-2 \nabla_\mu c$, so $c$ is constant. With $b=0$, $f=0$ and $M=0$, every component of \eqref{eq:SupercurvatureComponentsUVST} vanishes, so $\mathscr{R}=0$. The final statement then follows from \eqref{eq:2extendedMaximalSupersymmetryConditionsWithRsymmetryCzero}, which gives $R_{\mu\nu} = -8c^2 g_{\mu\nu}$.
\end{proof}

\begin{prop}\label{prop:PiZero}
Let $M$ be connected. Unless $b=0$ and $c$ is a non-zero constant on $M$, the map $\vartheta$ in \eqref{eq:RhoBilinearNequals2} factors through $\kappa$, so we can take $\pi =0$ and define $\theta_{\kappa(\Sigma)} := \vartheta (\Sigma)$, for all $\Sigma \in \odot^2 {\hat \fk}_{\bar 1}$, consistently. If $b=0$ and $c$ is a non-zero constant, then $\varphi$ is constant for every Killing spinor, and we can take $\pi = 2c\varphi$ and $\theta = - \Lambda$, as in \eqref{eq:PiThetaMaximalSUSY}.
\end{prop}

\begin{proof}
If $\kappa(\Sigma)=0$ then, by Lemma~\ref{lem:VarphiKappa}, $c \varphi(\Sigma) =0$ unless $b=0$ and $c$ is a non-zero constant. Hence $\vartheta(\Sigma) = 2 c \varphi(\Sigma) - b_{\kappa(\Sigma)} - \Lambda_{\kappa(\Sigma)} = 0$, i.e. $\ker \kappa \subset \ker \vartheta$. If $b=0$ then $\rd \varphi =0$ by the first identity in \eqref{eq:DKSBilinearsNEqualsTwoWithRsymmetry}, so $2 c \varphi$ is a constant element of $\fso(E)$ which commutes with $\beta$, i.e. it belongs to ${\hat \fk}_{\bar 0}^{(R)}$, and $\vartheta - 2c\varphi = - \Lambda_\kappa$.
\end{proof}

In particular, $|b|^2=0$ plays no special role: what matters is whether $b$ vanishes identically. The only background for which a non-zero $\pi$ is unavoidable is the maximally supersymmetric $\AdS_3$ background with $b=0$ and $c\neq 0$. There, taking ${\hat \epsilon} = s \otimes e_1 + t \otimes e_2$ with $s,t \in S$, the polarised value $\kappa ( s \otimes e_1 , t \otimes e_2 )$ vanishes while $\varphi ( s \otimes e_1 , t \otimes e_2 ) = {\bar s} t$ does not, so $\pi = 2c\varphi$ is genuinely needed. This is the familiar statement that the Killing superalgebra of $\AdS_3$ contains the R-symmetry in the bracket of two supercharges.

For any $X \in {\hat \fk}_{\bar 0}^{(KV)}$ and ${\hat \epsilon} \in {\hat \fk}_{\bar 1}$, with $\theta_\kappa = \vartheta$ as in Proposition~\ref{prop:PiZero}, the first identity in \eqref{eq:EvenOddOddJacobiVartheta} (with $\Omega =0$ and $\fso(E)$ abelian) together with \eqref{eq:EvenOddOddJacobiKappa} gives
\begin{equation}\label{eq:NablaXthetaKappa}
\nabla_X \theta_\kappa = 2 \vartheta ( {\hat \eL}_X {\hat \epsilon} + \theta_X {\hat \epsilon} , {\hat \epsilon} ) = \theta_{2 \kappa ( {\hat \eL}_X {\hat \epsilon} + \theta_X {\hat \epsilon} , {\hat \epsilon} )} = \theta_{[X,\kappa ]}~,
\end{equation}
where the middle equality uses that $\theta_\kappa = \vartheta$ holds on all of $\odot^2 {\hat \fk}_{\bar 1}$, since ${\hat \eL}_X + \theta_X$ preserves ${\hat \fk}_{\bar 1}$. This means that the first equation in \eqref{eq:ThetaKappaInvarianceVartheta} is satisfied provided \eqref{eq:NablaXthetaKappa} can be identified with $- \nabla_\kappa \theta_X$, for all ${\hat \epsilon} \in {\hat \fk}_{\bar 1}$ and $X \in {\hat \fk}_{\bar 0}^{(KV)}$. This is certainly the case for all $X \in [ {\hat \fk}_{\bar 1} , {\hat \fk}_{\bar 1} ] \subset {\hat \fk}_{\bar 0}^{(KV)}$. For any other $X \in {\hat \fk}_{\bar 0}^{(KV)}$, however, we need to know the details of $\theta_X$ before we can verify this condition. And that is something which cannot be deduced from Killing spinor equations alone.

\appendix

\section{\texorpdfstring{The $|B|^2 =0$ case for $\eN =2$ with R-symmetry}{The |B|² = 0 case for N=2 with R-symmetry}}
\label{sec:BSquaredZero}

Recall from \eqref{eq:2extendedMaximalSupersymmetryConditionsWithRsymmetryCzeroRescaled} that the conditions which define a maximally supersymmetric background with $|B|^2 =0$ are
\begin{equation}\label{eq:2extendedMaximalSupersymmetryConditionsWithRsymmetryCzeroRescaledNormBZero}
\nabla_\mu B_\nu = \tfrac{\sigma}{2} \varepsilon_{\mu\nu}{}^\rho B_\rho~, \quad R_{\mu\nu} =  B_\mu B_\nu - \half g_{\mu\nu}~.
\end{equation}
Furthermore, having made the redefinitions in \eqref{eq:Weylc}, the third identity in \eqref{eq:DKSBilinearsNEqualsTwoWithRsymmetry} becomes
\begin{equation}\label{eq:DKSBilinearsNEqualsTwoWithRsymmetryNormBZero}
\nabla_\mu  \kappa_\nu = - \varepsilon_{\mu\nu}{}^\rho ( B_\rho \varphi + \tfrac{\sigma}{2}  \kappa_\rho )~,
\end{equation}
for any Killing spinor ${\hat \epsilon}$, recalling that $\varphi := \varepsilon^{ij} {\bar \epsilon}^i \epsilon^j$ and $\kappa^\mu := {\bar \epsilon}^i \Gamma^\mu \epsilon^i$. Using \eqref{eq:2extendedMaximalSupersymmetryConditionsWithRsymmetryCzeroRescaledNormBZero} and \eqref{eq:DKSBilinearsNEqualsTwoWithRsymmetryNormBZero}, it follows that
\begin{equation}\label{eq:BDKappa}
\kappa^\nu \nabla_\mu B_\nu = B^\nu \nabla_\mu \kappa_\nu = \half \nabla_\mu B_\kappa~.
\end{equation}

If $B$ were to vanish at a point in $M$, the first condition in \eqref{eq:2extendedMaximalSupersymmetryConditionsWithRsymmetryCzeroRescaledNormBZero} is sufficient to guarantee that it must vanish everywhere. But $B =0$ is excluded because we are dealing with backgrounds that are not locally conformally flat. Consequently, we can assume that $B$ is nowhere vanishing.

Since $|B|^2 =0$, if $B_\kappa = 0$ at a point $p \in M$ then $| \kappa |^2 \geq 0$ at $p$. This can be proved using the fact that $| \kappa |^2 = | \kappa + \alpha B^\sharp |^2$ at $p$, for any $\alpha \in \RR$. So, by choosing a Witt basis $( e_+ , e_- , e_1 )$ on $V \cong T_p M$ such that $B^\sharp = e_-$ at $p$, we can select $\alpha = - \kappa^-$ at $p$, which implies $| \kappa |^2 = | \kappa^+ e_+ + \kappa^1 e_1 |^2 = ( \kappa^1 )^2 \geq 0$ at $p$. However, we also know from the second identity in \eqref{eq:TildeXiDotKappa} that $| \kappa |^2 = - \varphi^2$. So both $| \kappa |^2$ and $\varphi$ must vanish at $p$. This means that $\kappa$ and $B^\sharp$ must be collinear at $p$. Clearly this is impossible if $B_\kappa = 0$ at $p$ for all the Killing spinors (since the image of $\kappa$ spans $T_p M$). Thus, at each point in $M$, there must exist a Killing spinor for which $B_\kappa \neq 0$.


Now let us choose a coframe $( \theta^+ , \theta^- , \theta^1 )$ such that
\begin{equation}\label{eq:MetricOrientationWitt}
B = \theta^+~, \quad g = \theta^+ \otimes \theta^- + \theta^- \otimes \theta^+ + \theta^1 \otimes \theta^1~, \quad \varepsilon = \theta^+ \wedge \theta^- \wedge \theta^1~.
\end{equation}
Substituting \eqref{eq:MetricOrientationWitt} into the first condition in \eqref{eq:2extendedMaximalSupersymmetryConditionsWithRsymmetryCzeroRescaledNormBZero} implies\begin{equation}\label{eq:NablaEplus}
\rd \theta^+ = \sigma \theta^1 \wedge \theta^+~.
\end{equation}
For any Killing spinor with $B_\kappa \neq 0$, acting with $\iota_\kappa$ on \eqref{eq:NablaEplus} and using \eqref{eq:BDKappa} gives
\begin{equation}\label{eq:NablaEplusKappa}
\sigma \theta^1 = ( \theta^+_\kappa )^{-1} \rd \theta^+_\kappa + \sigma ( \theta^+_\kappa )^{-1}  \theta^1_\kappa \theta^+~.
\end{equation}
Substituting \eqref{eq:NablaEplusKappa} back into \eqref{eq:NablaEplus} then implies that
\begin{equation}\label{eq:NablaEplus2}
\rd ( ( \theta^+_\kappa )^{-1} \theta^+ ) = 0~.
\end{equation}
So, at least locally, we have 
\begin{equation}\label{eq:EplusLocalCoordinate}
\theta^+ = \theta^+_\kappa \rd u~,
\end{equation}
for some smooth function $u$ that we will take to be a local coordinate on $M$. In terms of a second local coordinate $x := \ln \theta^+_\kappa$, \eqref{eq:EplusLocalCoordinate} and \eqref{eq:NablaEplusKappa} become 
\begin{equation}\label{eq:Thetaux}
\theta^+ = \mathrm{e}^x \rd u~, \quad \sigma \theta^1 = \rd x + \sigma \theta^1_\kappa \rd u~.
\end{equation}
Having specified $u$ and $x$, we can define the final local coordinate $v$ such that
\begin{equation}\label{eq:Thetav}
\theta^- = \rd v + p \rd u + q \rd x~,
\end{equation}
for some $p,q \in C^\infty (M)$.
\footnote{If the final local coordinate $v^\prime$ were such that $\theta^- = r \rd v^\prime + p^\prime \rd u + q^\prime \rd x$, for some $r, p^\prime , q^\prime \in C^\infty (M)$, then we could always let $v := \int \rd v^\prime r$ with $p := p^\prime - \partial_u  \int \rd v^\prime r$ and $q := q^\prime - \partial_x  \int \rd v^\prime r$, and thereby recover \eqref{eq:Thetav}.}

With respect to the local coordinates above, the Killing vectors $B^\sharp = \partial_v$ and $\kappa = \partial_u + a \partial_v$, for some $a \in C^\infty (M)$. From \eqref{eq:BDKappa}, it follows that the Lie bracket $[ B^\sharp , \kappa ] =0$, so $a$ does not depend on $v$. 

In terms of the functions $H :=  2 \mathrm{e}^x p + ( \theta^1_\kappa )^2 $ and $G := \mathrm{e}^x q + \sigma \theta^1_\kappa$, the local form of the metric becomes
\begin{equation}\label{eq:guvx}
g = 2 \mathrm{e}^x \rd u \rd v + H \rd u^2 + 2 G \rd u \rd x +  \rd x^2~,
\end{equation}
while $\varepsilon = \sigma \mathrm{e}^x \rd u \wedge \rd v \wedge \rd x$. Since we know that $B^\sharp = \partial_v$ is a Killing vector of \eqref{eq:guvx}, both $H$ and $G$ do not depend on $v$. 

The only non-zero components of the Ricci tensor of \eqref{eq:guvx} are
\begin{equation}\label{eq:Ricciguvx}
R_{uv} = -\half \mathrm{e}^x~, \quad R_{xx} = -\half~, \quad R_{ux} = - \half G~, \quad R_{uu} = \partial_u \partial_x G - \half ( \partial_x^2 H - \partial_x H + H )~.
\end{equation}
Using \eqref{eq:Ricciguvx}, one finds that the second equation in \eqref{eq:2extendedMaximalSupersymmetryConditionsWithRsymmetryCzeroRescaledNormBZero} is equivalent to the single condition
\begin{equation}\label{eq:RicciguvxConditionGeneral}
\partial_u \partial_x G - \half ( \partial_x^2 H - \partial_x H ) = \mathrm{e}^{2x}~.
\end{equation}
This does not yet fix the $x$-dependence of $G$, but we still have the freedom to change coordinates $v \mapsto v + F(u,x)$, for any function $F$. This preserves the form of \eqref{eq:guvx}, as well as $\varepsilon$ and $B^\sharp = \partial_v$, and it sends $G \mapsto G + \mathrm{e}^x \partial_x F$ and $H \mapsto H + 2 \mathrm{e}^x \partial_u F$. Choosing $F$ such that $\mathrm{e}^x \partial_x F = -G$, we can set $G=0$; in particular, we may assume $\partial_x G =0$. Then \eqref{eq:RicciguvxConditionGeneral} becomes
\begin{equation}\label{eq:RicciguvxCondition}
\partial_x G =0~, \quad \partial_x^2 H - \partial_x H = -2 \mathrm{e}^{2x}~.
\end{equation}
Thus $G$ can only depend on $u$ while 
\begin{equation}\label{eq:Hux}
H = - \mathrm{e}^{2x} + K \mathrm{e}^x + L~,
\end{equation}
in terms of two functions $K$ and $L$ which both only depend on $u$. We have now solved both the required conditions in \eqref{eq:2extendedMaximalSupersymmetryConditionsWithRsymmetryCzeroRescaledNormBZero}. It only remains to choose a more appropriate set of coordinates so as to remove as many arbitrary parameters as possible. 

The first order of business is to get rid of $G$ and $K$. Let ${\hat G}$ and ${\hat K}$ respectively denote the anti-derivatives of $G$ and $K$ with respect to $u$ (i.e. $\partial_u {\hat G} = G$ and $\partial_u {\hat K} = K$). In terms of ${\hat G}$ and ${\hat K}$, let us define a new set of local coordinates:
\begin{equation}\label{eq:CoordinateChange1}
{\tilde v} := v + \half {\hat K}~, \quad {\tilde u} := \int \mathrm{e}^{- {\hat G}} ~, \quad  {\tilde x} := x + {\hat G}~.
\end{equation}
In these coordinates, the metric \eqref{eq:guvx} can be written 
\begin{equation}\label{eq:gTildeuvx}
g = 2 \mathrm{e}^{\tilde x} \rd {\tilde u} \rd {\tilde v} + ( - \mathrm{e}^{2 {\tilde x}} + {\tilde L} ) \rd {\tilde u}^2  +  \rd {\tilde x}^2~,
\end{equation}
where ${\tilde L} :=  ( L \mathrm{e}^{2 {\hat G}} - ( \partial_{\tilde u} {\hat G} )^2 ) $ depends only on ${\tilde u}$. 

The Killing vectors $B^\sharp = \partial_{\tilde v}$ and $\kappa = f \partial_{\tilde u} - f^\prime \partial_{\tilde x} - \mathrm{e}^{-{\tilde x}} f^{\prime\prime} \partial_{\tilde v}$, where $f := \mathrm{e}^{-{\hat G}}$ and $\prime$ here denotes $\partial_{\tilde u}$. In fact, a short calculation reveals that $\kappa$ is a Killing vector of \eqref{eq:gTildeuvx} if and only if 
\begin{equation}\label{eq:KappaKVCondition}
f^{\prime\prime\prime} - {\tilde L} f^\prime - \half {\tilde L}^\prime f =0~.
\end{equation}
It follows that 
\begin{equation}\label{eq:KappaKVCondition2}
l := {\tilde L} f^2 + ( f^\prime )^2 - 2 f f^{\prime\prime}~,
\end{equation}
is constant.

We can use $f$ to define the local coordinates
\begin{equation}\label{eq:CoordinateChange2}
{\bar v} := {\tilde v} + \mathrm{e}^{-{\tilde x}} f^{\prime} f^{-1}~, \quad {\bar u} := \int f^{-1}  ~, \quad  {\bar x} := {\tilde x} + \ln f~.
\end{equation}
In these coordinates, the metric \eqref{eq:gTildeuvx} becomes 
\begin{equation}\label{eq:gBaruvx}
g = 2 \mathrm{e}^{\bar x}  \rd {\bar u} \rd {\bar v} + ( - \mathrm{e}^{2 {\bar x}} + l ) \rd {\bar u}^2  + \rd {\bar x}^2~,
\end{equation}
in terms of the constant $l$ in \eqref{eq:KappaKVCondition2}, while the Killing vectors $B^\sharp = \partial_{\bar v}$ and $\kappa = \partial_{\bar u}$. We have now eliminated all the parameters which appeared in the original metric \eqref{eq:guvx}, except for the constant $l$. The final step is to show that one can always fix $l=0$ by an appropriate choice of local coordinates.

Let us drop the bars and define 
\begin{equation}\label{eq:gluvx}
g_{(l)} (u,v,x) = 2 \mathrm{e}^x  \rd u \rd v + ( - \mathrm{e}^{2x} + l ) \rd u^2  + \rd x^2~,
\end{equation} 
for any $l\in \RR$, in terms of coordinates $(u,v,x)$, as a one-parameter family of local metrics on $M$. For any $\alpha \in \RR$, it is easy to see that
\begin{equation}\label{eq:gluvxPMOne}
g_{( \mathrm{e}^{-2\alpha} l)} (u,v,x) = g_{(l)} ( \mathrm{e}^{-\alpha} u,v,x+\alpha )~.
\end{equation}   
If $l\neq 0$, this means we can always choose coordinates such that $l =\pm 1$. In addition, one finds that 
\begin{equation}\label{eq:gluvxPOne}
g_{(1)} (u,v,x) = g_{(0)} ( 1 - \mathrm{e}^{-u} , v + \mathrm{e}^{-x} , x+u )~,
\end{equation} 
and
\begin{equation}\label{eq:gluvxPOnem}
g_{(-1)} (u,v,x) = g_{(0)} ( 2 \tan ( \tfrac{u}{2} ) , v - \tan ( \tfrac{u}{2} ) e^{-x}  , x + 2 \ln ( \cos ( \tfrac{u}{2} ) ) )~.
\end{equation} 

In summary, for the case of $\eN =2$ with R-symmetry, we have shown that any maximally supersymmetric background with $|B|^2 =0$ that is not locally conformally flat must, for some choice of local coordinates, have a metric of the form quoted in \eqref{eq:BSquaredZeroMetric}.  

%
%

%
%

\section{Left-invariant metrics on three Lie groups}
\label{sec:LeftInvariantMetrics}

In this appendix we will prove that \eqref{eq:BSquaredPlusOneNegativeMetric} is a left-invariant metric on $SU(2)$, \eqref{eq:BSquaredPlusOneZeroMetric} is a left-invariant metric on $Heis_3$, while \eqref{eq:BSquaredPlusOnePositiveMetric} and \eqref{eq:BSquaredZeroMetric} are left-invariant metrics on $\RR^+ {\times} \Aff^+(1)$.

\subsection{\texorpdfstring{$SU(2)$}{SU(2)}}
\label{sec:SU2}

Let us parameterise the Lie group 
\begin{equation}\label{eq:SU2}
SU(2) = \left\{  
\begin{pmatrix} 
a & b \\
-{\bar b} & {\bar a} 
\end{pmatrix}  
\; \middle| \; a,b \in \CC~, \; |a|^2 + |b|^2 =1 \right\}~, 
\end{equation}
in terms of angular coordinates $( \theta , \phi , \psi )$, such that a typical element $\sigma ( \theta , \phi , \psi ) \in SU(2)$ is of the form
\begin{equation}\label{eq:SU2TypicalElement}
\sigma ( \theta , \phi , \psi ) =
\begin{pmatrix} 
\cos ( \tfrac{\theta}{2} ) \mathrm{e}^{\tfrac{i}{2} ( \phi + \psi )} & \sin ( \tfrac{\theta}{2} ) \mathrm{e}^{\tfrac{i}{2} ( \phi - \psi )} \\
- \sin ( \tfrac{\theta}{2} ) \mathrm{e}^{-\tfrac{i}{2} ( \phi - \psi )} & \cos ( \tfrac{\theta}{2} ) \mathrm{e}^{-\tfrac{i}{2} ( \phi + \psi )} 
\end{pmatrix}~.  
\end{equation} 

On the Lie algebra
\begin{equation}\label{eq:su2}
\fsu(2) = \left\{ 
\begin{pmatrix} 
i A & B + iC \\
-B + iC & -iA 
\end{pmatrix}  
\; \middle| \; A,B,C \in \RR \right\}~, 
\end{equation} 
we fix a basis
\begin{equation}\label{eq:su2Basis}
e_1 = \tfrac{i}{2} \!
\begin{pmatrix} 
1 & 0 \\
0 & -1 
\end{pmatrix}~, \quad 
e_2 = \tfrac{1}{2} \!
\begin{pmatrix} 
0 & 1 \\
-1 & 0 
\end{pmatrix}~, \quad
e_3 = \tfrac{i}{2} \!
\begin{pmatrix} 
0 & 1 \\
1 & 0 
\end{pmatrix}~. 
\end{equation} 

For any $\sigma ( \theta , \phi , \psi ) \in SU(2)$, the left-invariant Maurer-Cartan one-form $\lambda = \sigma^{-1} \rd \sigma \in \fsu (2)$ has components
\begin{equation}\label{eq:SU2LIOneForm}
\lambda^1 = \rd \psi + \cos \theta \rd \phi~, \quad \lambda^2 = \cos \psi \rd \theta + \sin \psi \sin \theta \rd \phi~, \quad \lambda^3 = - \sin \psi \rd \theta + \cos \psi \sin \theta \rd \phi~, 
\end{equation} 
relative to the basis \eqref{eq:su2Basis}. For any $\alpha \in \RR^\times$, the left-invariant lorentzian metric
\begin{equation}\label{eq:SU2LIMetric}
- \alpha^2  \lambda^1 \otimes \lambda^1 +  \lambda^2 \otimes \lambda^2 +  \lambda^3 \otimes \lambda^3 = - \alpha^2 ( \rd \psi + \cos \theta \rd \phi )^2 + \rd \theta^2 + \sin^2 \theta \, \rd \phi^2~, 
\end{equation}  
on $SU(2)$ matches $\alpha^{-2} g$ in \eqref{eq:BSquaredPlusOneNegativeMetric} if we identify $\theta = x - \tfrac{\pi}{2}$, $\phi = y$, $\psi = z$.

\subsection{\texorpdfstring{$Heis_3$}{Heis₃}}
\label{sec:Heis3}

Let us parameterise the Lie group 
\begin{equation}\label{eq:Heis3}
Heis_3 = \left\{  
\begin{pmatrix} 
1 & x & -z \\
0 & 1 & y \\
0 & 0 & 1  
\end{pmatrix}  
\; \middle| \; x,y,z \in \RR \right\}~, 
\end{equation}
in terms of coordinates $( x,y,z )$, with $\sigma ( x,y,z ) \in Heis_3$ denoting a typical element as in \eqref{eq:Heis3}.

On the Lie algebra
\begin{equation}\label{eq:heis3}
\mathfrak{heis}_3 = \left\{ 
\begin{pmatrix} 
0 & X & Z \\
0 & 0 & Y \\
0 & 0 & 0  
\end{pmatrix}  
\; \middle| \; X,Y,Z  \in \RR \right\}~, 
\end{equation} 
we fix a basis
\begin{equation}\label{eq:heis3Basis}
e_1 = 
\begin{pmatrix} 
0 & 0 & -1 \\
0 & 0 & 0 \\
0 & 0 & 0  
\end{pmatrix}~, \quad 
e_2 =
\begin{pmatrix} 
0 & 1 & 0 \\
0 & 0 & 0 \\
0 & 0 & 0   
\end{pmatrix}~, \quad
e_3 =
\begin{pmatrix} 
0 & 0 & 0 \\
0 & 0 & 1 \\
0 & 0 & 0  
\end{pmatrix}~. 
\end{equation} 

For any $\sigma ( x,y,z ) \in Heis_3$, the left-invariant Maurer-Cartan one-form $\lambda = \sigma^{-1} \rd \sigma \in \mathfrak{heis}_3$ has components
\begin{equation}\label{eq:Heis3LIOneForm}
\lambda^1 = \rd z + x \rd y~, \quad \lambda^2 = \rd x~, \quad \lambda^3 = \rd y~, 
\end{equation} 
relative to the basis \eqref{eq:heis3Basis}. The left-invariant lorentzian metric
\begin{equation}\label{eq:Heis3LIMetric}
- \lambda^1 \otimes \lambda^1 + \lambda^2 \otimes \lambda^2 + \lambda^3 \otimes \lambda^3 = - ( \rd z + x \rd y )^2 + \rd x^2 + \rd y^2~, 
\end{equation}  
on $Heis_3$ is precisely the same as $g$ in \eqref{eq:BSquaredPlusOneZeroMetric}.

\subsection{\texorpdfstring{$\RR^+ {\times} \Aff^+(1)$}{ℝ+ × Aff+(1)}}
\label{sec:RAff1}

Let us parameterise the Lie group
\begin{equation}\label{eq:RAff1}
\RR^+ {\times} \Aff^+(1) = \left\{  
\begin{pmatrix} 
\mathrm{e}^z & 0 & 0 \\
0 & \mathrm{e}^{-x} & y \\
0 & 0 & 1  
\end{pmatrix}  
\; \middle| \; x,y,z \in \RR \right\}~, 
\end{equation}
in terms of coordinates $( x,y,z )$, with $\sigma ( x,y,z ) \in \RR^+ {\times} \Aff^+(1)$ denoting a typical element as in \eqref{eq:RAff1}.

On the Lie algebra
\begin{equation}\label{eq:Raff1}
\RR \oplus \mathfrak{aff}(1) = \left\{ 
\begin{pmatrix} 
Z & 0 & 0 \\
0 & X & Y \\
0 & 0 & 0  
\end{pmatrix}  
\; \middle| \; X,Y,Z  \in \RR \right\}~, 
\end{equation} 
we fix a basis
\begin{equation}\label{eq:Raff1Basis}
e_1 = 
\begin{pmatrix} 
1 & 0 & 0 \\
0 & 0 & 0 \\
0 & 0 & 0  
\end{pmatrix}~, \quad 
e_2 =
\begin{pmatrix} 
0 & 0 & 0 \\
0 & 1 & 0 \\
0 & 0 & 0   
\end{pmatrix}~, \quad
e_3 =
\begin{pmatrix} 
0 & 0 & 0 \\
0 & 0 & 1 \\
0 & 0 & 0  
\end{pmatrix}~. 
\end{equation} 

For any $\sigma ( x,y,z ) \in \RR^+ {\times} \Aff^+(1)$, the left-invariant Maurer-Cartan one-form $\lambda = \sigma^{-1} \rd \sigma \in \RR \oplus \mathfrak{aff}(1)$ has components
\begin{equation}\label{eq:RAff1LIOneForm}
\lambda^1 = \rd z~, \quad \lambda^2 = -\rd x~, \quad \lambda^3 = \mathrm{e}^x \rd y~, 
\end{equation} 
relative to the basis \eqref{eq:Raff1Basis}. For any $\tau =\pm 1$ and $\beta \in \RR^\times$, the left-invariant lorentzian metric
\begin{equation}\label{eq:RAff1LIMetric1}
\tau \beta^2  ( \lambda^1 + \lambda^3 ) \otimes ( \lambda^1 + \lambda^3 ) + \lambda^2 \otimes \lambda^2 - \tau \lambda^3 \otimes \lambda^3 = \tau \beta^2 ( \rd z + \mathrm{e}^{x} \rd y )^2 +\rd x^2 - \tau \mathrm{e}^{2x} \rd y^2~, 
\end{equation}  
on $ \RR^+ {\times} \Aff^+(1)$ is precisely the same as $\beta^{-2} g$ in \eqref{eq:BSquaredPlusOnePositiveMetric}. Moreover, the left-invariant lorentzian metric
\begin{equation}\label{eq:RAff1LIMetric2}
\lambda^1 \otimes \lambda^3 + \lambda^3 \otimes \lambda^1 + \lambda^2 \otimes \lambda^2 -  \lambda^3 \otimes \lambda^3 = 2 \mathrm{e}^x  \rd z \rd y + \rd x^2 - \mathrm{e}^{2x} \rd y^2~, 
\end{equation}  
on $ \RR^+ {\times} \Aff^+(1)$ matches $g$ in \eqref{eq:BSquaredZeroMetric} if we identify $y=u$ and $z=v$.

\providecommand{\href}[2]{#2}\begingroup\raggedright\endgroup

\end{document}